\documentclass[aip,jcp,reprint,amsmath,amssymb,floatfix]{revtex4-2}
\usepackage{lipsum}
\usepackage{bm}
\usepackage[hidelinks]{hyperref}
\def\equationautorefname~#1\null{Eq.~(#1)\null}%
\hypersetup{breaklinks=true}
\hypersetup{
    colorlinks=true,
    linkcolor=blue,
    filecolor=magenta,
    urlcolor=blue,
}
\usepackage{xspace}
\usepackage{xcolor}
\usepackage{mathtools,amssymb,amscd,amsthm,amsmath,graphicx,color,bbm,bm,amsbsy,amsfonts}
\usepackage{braket}
\usepackage{booktabs}
\usepackage[inline]{enumitem}
\usepackage[normalem]{ulem}
\usepackage{array}
\usepackage{siunitx}
\usepackage{multirow}
\usepackage{threeparttable}
\newcolumntype{R}[1]{>{\raggedleft\arraybackslash}p{#1}}
\newcolumntype{L}[1]{>{\raggedright\arraybackslash}p{#1}}
\newcolumntype{C}[1]{>{\centering\arraybackslash}p{#1}}

\AtBeginDocument{\def\selectlanguage#1{}}

\begin{document}

\title{Efficient Fluctuation-Rescaled Acceptance Criterion for Replica-Exchange Path-Integral Molecular Dynamics}

\author{Jan-Niklas Mohr}
\altaffiliation{Present address: Institute for Interface Physics and Engineering, Hamburg University of Technology, Am Schwarzenberg-Campus 1, 21073 Hamburg, Germany}
\affiliation{Max Planck Institute for the Structure and Dynamics of Matter, Luruper Chaussee 149, 22761 Hamburg, Germany}

\author{Shubham Sharma}
\affiliation{Max Planck Institute for the Structure and Dynamics of Matter, Luruper Chaussee 149, 22761 Hamburg, Germany}

\author{Mariana Rossi}
\email{mr2102@cam.ac.uk}
\affiliation{Max Planck Institute for the Structure and Dynamics of Matter, Luruper Chaussee 149, 22761 Hamburg, Germany}
\affiliation{Yusuf Hamied Department of Chemistry, University of Cambridge, Lensfield Road, Cambridge CB2 1EW, United Kingdom}

\begin{abstract}
Replica-exchange path-integral molecular dynamics (REPIMD) combines enhanced sampling with nuclear quantum effects, but its exchange efficiency decreases at the low temperatures where these effects matter most. The reason stems from the internal ring-polymer modes, whose spring energy enters the acceptance probability. Since the number of ring-polymer beads $P$ needed for convergence of quantum observables grows as the temperature decreases, the temperature spacing must shrink and many more replicas are needed, dramatically increasing the cost of such simulations. We propose an acceptance criterion that obeys detailed balance and, through a temperature-dependent rescaling of the ring-polymer fluctuations around the centroid, makes the spring energy invariant under exchange. The acceptance then depends only on potential-energy differences, and the required temperature spacing becomes independent of $P$. Implemented in a one-dimensional reference code and the i-PI code, the method was tested on systems of increasing complexity. For a 1D asymmetric double-well potential and a rugged multi-well potential, we observe increased acceptance rates and decreased round-trip times at fixed numbers of temperature replicas. We then apply the method to a water molecule and a 972-atom TaS$_2$ monolayer. The proposed rescaling restores efficient exchange for the water molecule and substantially improves mixing along the temperature ladder for TaS$_2$. Our acceptance criterion thus provides an efficient tool for sampling free energies and studying phase transitions which are impacted by nuclear quantum effects.

\end{abstract}

\maketitle

\section{Introduction}
Predicting the relative stability of competing phases and their transition temperatures requires sampling free-energy landscapes that often contain several metastable minima, separated by barriers that are rarely crossed on simulation timescales. When light nuclei or low temperatures are involved, nuclear quantum effects (NQEs) such as zero-point energy and tunneling can shift these free-energy differences and transition temperatures \cite{markland_ceriotti_Nqe_mainstream, Ceriotti2013}, as shown, for example, for hydrogen-bonded ferroelectrics, superconducting hydrides, and charge-density-wave materials \cite{yang_deuteration_2024, taureau_quantum_2024, Zheng2022}. Path-integral molecular dynamics (PIMD) \cite{Chandler1981, Parrinello1984} captures NQEs in equilibrium properties, but just like molecular dynamics (MD), it is not necessarily efficient in sampling rugged energy landscapes.

Replica exchange, also known as parallel tempering, is a popular strategy to increase the efficiency of free-energy sampling~\cite{Earl2005}. Replicas  of the system are simulated in parallel at different temperatures, and configurations are periodically exchanged between neighboring temperatures according to a Metropolis criterion \cite{Metropolis} that preserves detailed balance. Configurations trapped at low temperature can therefore escape through high-temperature replicas, where barriers are easily crossed. The method was introduced for Monte Carlo simulations \cite{SpinGlasses_MC, Geyer1991MCMCML, SpinGlasses_MC2} and adapted to MD (REMD) by Sugita and Okamoto \cite{sugita1999}. For REMD Ref.~\cite{sugita1999} suggests rescaling the momenta upon exchange so that the kinetic energy does not contribute to the acceptance criterion, making the efficiency of replica exchange controlled by the overlap of the potential energy distributions of neighboring replicas \cite{Kofke2002}.
Because the mean energy difference between neighboring replicas grows approximately linearly with the number of degrees of freedom $N_\mathrm{dof}$, while the widths of their energy distributions grow approximately only as $N_\mathrm{dof}^{1/2}$, the relative temperature spacing must shrink approximately as $N_\mathrm{dof}^{-1/2}$, which sets the number of replicas needed to span a given temperature range.

Replica exchange was combined with path-integral Monte Carlo and with PIMD in studies of quantum clusters in the early 2000s \cite{Sabo2004, Predescu2005, Shin2004}. Path-integral replicas with increasing degrees of ring-polymer contraction have also been coupled by replica exchange, to accelerate the sampling of classical conformational space~\cite{voth2014}. A general implementation of replica-exchange PIMD (REPIMD), in which any ensemble parameter such as temperature or pressure can be exchanged, was later introduced in the i-PI code~\cite{kapil_i-pi_2019, Litman2024}. When the protocol needs to include low temperatures, however, REPIMD becomes inefficient. Its acceptance criterion contains not only the potential energy but also the ring-polymer spring energy, introducing  $N_\mathrm{dof}(P-1)$ internal modes, where $P$ is the number of beads in the ring polymer. This term is not rescaled upon exchange and therefore these modes act as additional degrees of freedom. Since the number of beads needed to converge the quantum statistics grows as the temperature is lowered, the  temperature spacing shrinks approximately as $(N_{\mathrm{dof}}P)^{-1/2}$ instead of $N_\mathrm{dof}^{-1/2}$. In large systems or with REPIMD simulations that need to sample lower temperatures, exchanges can thus stall almost completely unless one goes to an extremely large number of temperature replicas, as reported for the charge-density-wave material TaS$_2$ by Schobert \textit{et al.} \cite{schobert_2024_lattice_downfolding}. The central question is therefore how to make the spring term invariant under exchange in order to improve the swap efficiency of REPIMD.

\begin{figure}[htbp]
    \centering
    \includegraphics[width=3.25in]{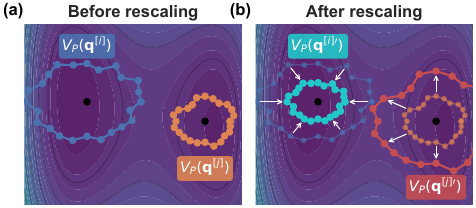}
    \caption{Schematic illustration of replica exchange with bead fluctuation-rescaling. (a) Before rescaling, replica $i$ ($T_m$) (blue) shows larger ring-polymer fluctuations than replica $j$ ($T_n$) (orange). (b) After rescaling and exchange, bead coordinates are rescaled (turquoise and red) and temperatures are swapped, preserving the centroid while adapting the internal fluctuations to the new temperature. This transformation ensures invariance of the spring contribution and consistent sampling after exchange.}
    \label{fig:ring_polymer_exchange.pdf}
\end{figure}

Here, we remove this limitation by proposing a method we call fluctuation-rescaled REPIMD (frREPIMD). In analogy to the momentum rescaling in REMD, the bead fluctuations around the ring-polymer centroid are rescaled upon exchange to match the target temperature, while the centroid itself is left unchanged (\autoref{fig:ring_polymer_exchange.pdf}). A related scaling of fluctuation coordinates has been used to derive path-integral virial energy estimators \cite{yamamoto_2005_coordinate_rescaling}, and in random-series formulations of path-integral Monte Carlo~\cite{Sabo2004}. Under the rescaling, the spring energy is invariant, the phase-space volume is conserved, and the acceptance criterion depends only on potential energies evaluated at the original and rescaled bead positions. The required temperature spacing therefore no longer depends on $P$, at the cost of $2P$ additional potential-energy evaluations per attempted pair exchange. We validate the method on systems of increasing complexity, from one-dimensional model potentials to a single water molecule and a TaS$_2$ monolayer.

The remainder of this work is structured as follows: Section~\ref{sec:theory} derives the frREPIMD acceptance criterion and discusses its theoretical foundations and practical implications. Section~\ref{sec:discussion} presents benchmark simulations and applications to representative systems and Section~\ref{sec:conclusion} summarizes the findings and provides an outlook on future extensions.

\section{Theoretical and Computational Methods}
\label{sec:theory}

\subsection{Replica Exchange Path-Integral Molecular Dynamics}

The PIMD formalism can be combined with REMD to account for NQEs while preserving the improved barrier crossing enabled by replica exchange. The PIMD Hamiltonian is given by,
\begin{equation}
\begin{gathered}
    H_P(\mathbf{p}, \mathbf{q}) = K_P(\mathbf{p}) + S(\mathbf{q}) + V_P(\mathbf{q}) \\
    = \frac{1}{P}\sum_{u=1}^{P}\left[ \frac{\mathbf{p}_u^2}{2M} + \frac{M\omega_P^2}{2}(\mathbf{q}_{u+1}-\mathbf{q}_{u})^2 + V(\mathbf{q}_u)\right]\,,
\end{gathered}
\label{eq:PIMDHamiltonian}
\end{equation}
where $\mathbf{q}, \mathbf{p}$ represent the coordinates and momenta of the system, $P$ is the number of beads, $M$ the particle mass, $\omega_P = P/(\beta\hbar)$ the ring-polymer frequency, and $V(\mathbf{q}_u)$ the physical potential. In REPIMD, the spring term $S(\mathbf{q})$ also enters the generalized weight factor $W$:
\begin{equation}
    W = \exp\!\left\{
        -\sum_{i=1}^{N} \beta_{m(i)}
        \left[
            K_P^{[i]} + V_P^{[i]} + S_m^{[i]}
        \right]
    \right\},
\label{eq:generalized_weight_REPIMD}
\end{equation}
where $N$ is the number of temperature replicas, $K_P^{[i]} \equiv K_P(\mathbf{p}^{[i]})$,
$V_P^{[i]} \equiv V_P(\mathbf{q}^{[i]})$, and
$S_m^{[i]} \equiv S(\mathbf{q}^{[i]}; \beta_m)$.
For an exchange between replicas $i$ and $j$ at
temperatures $T_m$ and $T_n$, if the momenta are rescaled as $p_m^{[i]} \rightarrow \sqrt{\frac{T_n}{T_m}}p_m^{[i]}$ and $p_n^{[j]}\rightarrow \sqrt{\frac{T_m}{T_n}}p_n^{[j]}$ \cite{sugita1999},
enforcing detailed balance   yields the acceptance exponent
\begin{equation}
    \Delta = (\beta_n - \beta_m)
    \left[
        V_P^{[i]} - V_P^{[j]}
        - \frac{\beta_m}{\beta_n}S_m^{[i]} + \frac{\beta_n}{\beta_m}S_n^{[j]}
    \right]\,,
\label{eq:REPIMDACCEPTANCE}
\end{equation}
and the exchange is accepted with probability $\min(1, e^{-\Delta})$ according to the Metropolis criterion \cite{Metropolis}.

As discussed in the introduction, the spring term can limit the exchange efficiency for simulations requiring a larger number of beads $P$. The spring energy $\beta_m S_m^{[i]}$ describes the
$N_\mathrm{dof}(P-1)$ internal (non-centroid) modes of the ring polymer, with
$N_\mathrm{dof}=3N_\mathrm{at}$ for $N_\mathrm{at}$ atoms. In contrast to the momenta,
these modes are not rescaled upon exchange, and their contribution to
\autoref{eq:REPIMDACCEPTANCE} reads
\begin{equation}
  \Delta_S = \left(\frac{\beta_m}{\beta_n}-1\right)\beta_m S_m^{[i]}
           + \left(\frac{\beta_n}{\beta_m}-1\right)\beta_n S_n^{[j]}. \label{eq:deltas}
\end{equation}

For converged $P$, most internal modes are dominated by the springs and are nearly
harmonic, so that each reduced spring energy is Gamma distributed with mean and
variance $N_\mathrm{dof}(P-1)/2$. This gives
\begin{equation}
\label{delta_s}
  \langle \Delta_S \rangle \approx \frac{N_\mathrm{dof}(P-1)}{2}\,
  \frac{(\beta_n-\beta_m)^2}{\beta_n\beta_m}
\end{equation}
and, approximating the distribution of $\Delta_S$ as Gaussian, an average acceptance probability of
$\mathrm{erfc}\big(\sqrt{\langle\Delta_S\rangle}/2\big)$ due to the spring term
alone~\cite{Predescu2004_IBF} (supplementary material, Sec.~S1.2). The internal modes
thus act as additional degrees of freedom whose energy is not rescaled, so that the
largest relative temperature spacing that maintains a given
acceptance probability scales as $[N_\mathrm{dof}(P-1)]^{-1/2}$.
Because $P$ is set by the lowest temperature and used for all replicas, the number of
temperature replicas needed to span a given temperature range at fixed acceptance
grows approximately as $\sqrt{P}$. Equivalently, expanding \autoref{eq:REPIMDACCEPTANCE} to first order in
$\beta_n-\beta_m$, we notice that the conventional exchange protocol is controlled by the fluctuations of the
primitive energy estimator, whose variance grows linearly with
$P$~\cite{Herman1982, CaoBerne1989}.

\subsection{Fluctuation-Rescaled Replica Exchange Path-Integral Molecular
Dynamics}

To remove the spring contribution penalty from the acceptance criterion, we introduce a rescaling of the ring-polymer fluctuations, analogous to the momentum rescaling used in standard REMD \cite{sugita1999}. The same transformation, with the centroid as reference point, has been used to derive the centroid-virial energy estimator \cite{yamamoto_2005_coordinate_rescaling}.

Each ring-polymer bead coordinate is decomposed into its centroid and internal
fluctuation,
\begin{equation}
    \mathbf{q}_u^{[i]} = \bar{\mathbf{q}}^{[i]} + \delta\mathbf{q}_u^{[i]},
    \qquad
    \bar{\mathbf{q}}^{[i]} = \frac{1}{P}\sum_{u=1}^{P}\mathbf{q}_u^{[i]},
\label{eq:decomposition}
\end{equation}
with $\sum_{u=1}^{P}\delta\mathbf{q}_u^{[i]} = 0$.
We define rescaled coordinates that leave the centroid unchanged while
scaling only the internal fluctuations,
\begin{equation}
    \mathbf{q}_u^{[i]\prime}
    = \bar{\mathbf{q}}^{[i]}
    + \alpha_{m\rightarrow n}\,\delta\mathbf{q}_u^{[i]},
\label{eq:rescaled_coords}
\end{equation}
and analogously for replica $j$ with $\alpha_{n\rightarrow m}$.
Requiring the spring contribution to be invariant under this
transformation and using $\omega_{P,m} = P/(\beta_m\hbar)$,
the scaling factors become
\begin{equation}
    \alpha_{m\rightarrow n} = \sqrt{\frac{T_m}{T_n}},
    \qquad
    \alpha_{n\rightarrow m} = \sqrt{\frac{T_n}{T_m}}\,.
\label{eq:alpha}
\end{equation}
The rescaled bead coordinates are therefore
\begin{equation}
    \mathbf{q}_u^{[i]\prime}
    = \bar{\mathbf{q}}^{[i]}
    + \sqrt{\frac{T_m}{T_n}}
    \left(\mathbf{q}_u^{[i]} - \bar{\mathbf{q}}^{[i]}\right),
\label{eq:explicit_rescaling}
\end{equation}
and analogously for replica $j$ with $T_m \leftrightarrow T_n$.
Since both the kinetic and spring contributions are invariant under the
combined rescaling, the modified acceptance exponent $\Delta'$ depends
only on the potential energy at the original and the rescaled coordinates,
\begin{equation}
    \Delta' =
    \beta_n \left( \tilde{V}_P^{[i]} - V_P^{[j]} \right)
    + \beta_m \left( \tilde{V}_P^{[j]} - V_P^{[i]} \right),
\label{eq:frREPIMD_acceptance}
\end{equation}
where $\tilde{V}_P^{[i]} \equiv V_P(\mathbf{q}^{[i]\prime})$.
By stretching or contracting the bead fluctuations around the centroid, the rescaling adapts the ring-polymer configurations to the target temperature distribution.

Because the exchange now involves a transformation of coordinates and momenta
rather than a pure swap, detailed balance in general requires the Metropolis
ratio to be multiplied by the Jacobian determinant $|J|$ of the transformation,
i.e.\ the factor by which it changes the phase-space volume, giving an acceptance
probability $\min\{1, |J|\,e^{-\Delta'}\}$. In frREPIMD this factor is one, as the
fluctuations of one replica are contracted by $\alpha_{m\to n}$ while those of the
other are expanded by $\alpha_{n\to m}=1/\alpha_{m\to n}$, and the momenta are
scaled in the same reciprocal way.
This compensation requires both replicas to have the same number of beads, which
is why we keep the same $P$ at all temperatures.

This relation can also be understood in terms of the types of estimators entering the acceptance criterion. To first order in $\beta_n-\beta_m$, the frREPIMD exchange criterion $\Delta'$ is controlled by the
fluctuations of the centroid-virial energy
estimator~\cite{Herman1982, CaoBerne1989, yamamoto_2005_coordinate_rescaling}, whose
variance does not grow with $P$ (supplementary material, Sec.~S1.3). The required
temperature spacing therefore becomes independent of the number of beads. It is,
however, set by the fluctuations of both the potential and the quantum kinetic energy.

\subsection{Implementation}
\label{sec: implementation}
The fluctuation-rescaled acceptance scheme was implemented in a custom one-dimensional PIMD framework \cite{mohr_1d_remd_2026} to benchmark the new method against conventional methods using simple model potentials. Following this initial validation, the scheme was integrated into the universal force engine i-PI \cite{Litman2024} to extend its application to more realistic systems \cite{mohr_frrepimd_2026}.

After a predefined number of MD steps, the algorithm selects a set of disjoint pairs of temperature replicas for an exchange attempt. The bead fluctuations are then rescaled according to \autoref{eq:explicit_rescaling} and the corresponding momenta are rescaled by the usual criterion\cite{sugita1999}. The potential energies of the rescaled configurations are evaluated and used to calculate the acceptance probability according to \autoref{eq:frREPIMD_acceptance}. The proposed exchange is subsequently accepted or rejected using the Metropolis criterion~\cite{Metropolis}. If accepted, the rescaled coordinates and momenta are used to continue the MD simulations at the respective temperatures. If rejected, the original state is restored and the replicas continue in their original temperature slot.

An important aspect of the modified scheme is the additional computational cost of evaluating the potential energies of the rescaled configurations at each exchange attempt. For conventional REPIMD, the computational cost per MD step is
\begin{equation}
    t = t_\mathrm{O} + N P\, t_\mathrm{F}\,,
\end{equation}
where $t_\mathrm{O}$ denotes the overhead, $t_\mathrm{F}$ is the time required for a single force evaluation, $N$ is the number of temperature replicas, and $P$ is the number of beads.
The exchange step of conventional REPIMD requires no extra energy or force evaluations in addition to those already needed for the dynamics propagation. In frREPIMD, however, each proposed exchange between two replicas with $P$ beads requires $2P$ additional potential-energy evaluations, because each replica has $P$ beads, and potential energies (and forces) must be evaluated at the rescaled positions of every bead.
Assuming nearest-neighbor pairing, there are on average $(N-1)/2$
pairs per exchange attempt. With an exchange attempt after every MD step, the
additional force evaluations yield\footnote{For mixed pairing, $(N-1)/2$ is replaced by the mean number of proposed pairs per exchange attempt, weighted by the probabilities of the pairing schemes.}
\begin{equation}
  t' = t + \frac{N-1}{2}\cdot 2P\,t_F = t_O + (2N-1)P\,t_F .
\end{equation}

Although these additional evaluations increase the computational cost of each exchange attempt, the improved acceptance rates allow the use of far fewer temperature replicas (smaller $N$) and lead to faster convergence of the replica-exchange sampling due to its increased round-trip efficiency. In fact, one can estimate at which number of beads frREPIMD requires half as many replicas as REPIMD for the same acceptance, which compensates its additional cost when exchanges are attempted at every MD step (see supplementary material, Sec.~S1.4). For a typical vibrational mode in systems containing heavy and light atoms, of 1700~cm$^{-1}$, this break-even point lies at $P \approx 600$ at 20\,K and $P \approx 30$ at 300\,K, under a harmonic approximation. We note that lower-frequency modes and higher-temperature replicas favor frREPIMD more strongly, and attempting exchange every 10 steps would decrease the compensation point for $P$ by a further factor of 2.

These considerations also show that the geometric temperature ladder commonly used in replica exchange~\cite{Kofke2002, Predescu2004_IBF} is not optimal for frREPIMD. In REPIMD, the spring term makes the fluctuations of the primitive estimator relative to $k_\mathrm{B}T$ almost independent of temperature, so that a geometric ladder yields similar acceptance rates for all neighboring pairs. In frREPIMD, the fluctuations of the centroid-virial estimator relative to $k_\mathrm{B}T$ grow as the temperature decreases, and replicas should be placed more densely at low temperatures. In the quantum regime, spacing the replicas uniformly in $T^{-1/2}$ equalizes the acceptance rates (supplementary material, Sec.~S1.4). The temperature ladder can also be adapted from the acceptance rates measured in a short preliminary run \cite{Katzgraber2006, Syed2022}.

\subsection{Comparison of Distributions}
\label{sec:wasserstein}

To quantify agreement between sampled distributions in the following benchmarks, we use the Wasserstein-1 distance.\cite{ramdas_wasserstein_2017} In one dimension, it is given by $W_1(A,B)=\int_{-\infty}^{\infty}|F_{A}(x)-F_{B}(x)|\,\mathrm{d}x$, where $F_{A}$ and $F_{B}$ are the cumulative distribution functions of the two distributions $A$ and $B$, respectively.\cite{villani_optimal_2009} $W_1$ is the minimum average distance by which probability mass must be moved to transform one distribution into the other. It has the same units as the observable and is computed directly from the empirical samples without binning. For a pure shift by $\Delta$, $W_1=|\Delta|$. To compare distances across observables and temperatures, we divide $W_1(A,B)$ by the arithmetic mean of the standard deviations of the two samples, $\sigma=(\sigma_{A}+\sigma_{B})/2$, and express the result as a percentage, $W_1^\ast=100\,W_1/\sigma$. For each trajectory, we also compute $W_1$ between its first and second halves after discarding the initial equilibration, normalized by the standard deviation of the full equilibrated trajectory and expressed as a percentage, $W_{1,\mathrm{half}}^\ast$. This half-split reference provides an empirical scale for assessing the magnitude of differences between trajectories.

Smaller values of $W_1^\ast$ correspond to closer agreement between the sampled distributions, with zero meaning identical empirical distributions. When the normalized distance is comparable to the half-split reference, the difference between the sampled distributions is on the same scale as the variation observed between halves of individual trajectories. Substantially larger distances reflect poorer agreement.

\section{Results and Discussion}
\label{sec:discussion}

\subsection{One-Dimensional Potentials}
\label{sec:One-Dimensional Oscillator}
We begin by studying the efficiency of our method for a single particle moving in one-dimensional external potentials, which have also been used in previous work by Peng \textit{et al.} \cite{voth2014}. We adopt the same convergence parameter used there, which provides insight into the sampling efficiency of the method. It is defined as
\begin{equation}
    \chi(t) = \int \Bigl[ \rho(x,t) - \rho_B(x) \Bigr]^2 \, \mathrm{d}x \;, \label{eq:chi}
\end{equation}
the integrated squared difference between the sampled distribution $\rho(x,t)$ and the exact Boltzmann distribution $\rho_B(x)$. This quantity measures the deviation between the two distributions and thus serves as a direct measure of sampling quality.

In our simulations we recorded this parameter at each iteration to have direct insights into the differences of both distributions over the total simulation time. In the case of the classical nuclei (MD and REMD) we evaluated $\chi$ directly from the potential energy function. For each bin center $c$, the unnormalized weight is $\rho_\mathrm{B,unnorm}(c)=\exp{\left [ -\beta V(c)\right]}$ where $V$ is the external potential. The normalization constant $Z$ is obtained by numerical integration and the normalized distribution is given by $\rho_\mathrm{B}=\rho_\mathrm{B,unnorm}/Z$. For the path-integral methods (PIMD, REPIMD and frREPIMD) the classical Boltzmann factor is not appropriate. Instead the reference distribution is given by the diagonal of the quantum Boltzmann operator in the position basis. %
Evaluating it on a complete set of energy eigenstates yields
\begin{equation}
    \rho_\mathrm{B}(c)=\frac{1}{Z}\sum_n \mathrm{e}^{-\beta E_n}|\Psi_n(c)|^2\,,
\end{equation}
where $E_n$ and $\Psi_n$ are eigenvalues and eigenfunctions. The kinetic energy operator is represented in a discrete variable representation \cite{Schwartz1985HighAccuracy, Colbert1992NovelDVR} and the Hamiltonian matrix is numerically diagonalized to obtain a finite number of eigenstates. The Boltzmann weights are used to construct the thermal density and the distribution is normalized.
The sampled distribution $\rho(x,t)$ entering \autoref{eq:chi} is obtained from a histogram of all bead positions.

\subsubsection{Asymmetric Double-Well Potential}
\label{sec:Asymmetric Double-Well Potential}
The first model potential is an asymmetric double well defined as
\begin{equation}
    V(x)=Ax^2+Bx^3+Cx^4\,,
\end{equation}
where $A = -70.0\;\si{kcal\,mol^{-1}\,\text{\AA}^{-2}}$, $B = 1.0\;\si{kcal\,mol^{-1}\,\text{\AA}^{-3}}$, and $C = 250.0\;\si{kcal\,mol^{-1}\,\text{\AA}^{-4}}$. This canonical model is widely used in transition-state theory \cite{Thompson1999JCP}, in the analysis of tunneling splittings \cite{Wu2016JCP} and in Bose-Einstein-condensate physics \cite{Albiez2005PRL}. The advantage of such a simple model is that it isolates the essential physics of bistable systems while remaining controllable and numerically inexpensive, making it an ideal benchmark for methods such as the one we propose.

The mass of the particle was set to that of a hydrogen atom. We ran MD, PIMD, REMD, REPIMD, and frREPIMD simulations for a total time of $2.5\,\si{ns}$ and a time step of $0.25\;\mathrm{fs}$ to ensure converged statistics. Temperature was controlled using a PILE-L thermostat\cite{Ceriotti2010} with a time constant of $9.68\;\mathrm{fs}$. For the replica-exchange methods, we used 5 temperature replicas between $300\,\si{K}$ and $800\,\si{K}$ and exchange attempts at every MD step using a nearest-neighbor even-odd scheme. The path-integral simulations employed 64 beads, for which the quantum kinetic energy, evaluated with the centroid-virial estimator, is converged to within $0.035\,\mathrm{kcal\,mol^{-1}\,atom^{-1}}$ (Figure~S5). The MD and PIMD simulations were carried out for fixed temperatures of $300\,\si{K}$, $500\,\si{K}$ and $800\,\si{K}$.

The two minima of the potential are separated by an energy difference of $0.1\,\mathrm{kcal\,mol^{-1}}$ and an energy barrier of approximately $5.0\,\mathrm{kcal\,mol^{-1}}$. This barrier is significantly larger than the available thermal energy $k_\mathrm{B}T \approx 0.6\,\mathrm{kcal\,mol^{-1}}$ at $300\,\si{K}$, rendering the system a challenging test case for conventional classical MD and also PIMD.

\begin{figure}[htbp]
    \centering
    \includegraphics[width=3.25in]{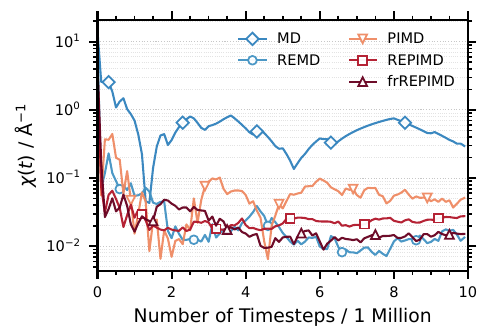}
    \caption{Convergence of $\chi(t)$ [\autoref{eq:chi}] for the one-dimensional asymmetric double-well potential over ten million simulation steps at $300\,\si{K}$, comparing classical MD, REMD, PIMD, REPIMD, and frREPIMD. Note that different reference Boltzmann distributions $\rho_B$ are used for the classical and quantum simulations. Classical MD remains trapped in a single basin and fails to converge to the correct distribution, while REMD, aided by replica exchange, converges rapidly despite the absence of NQEs. Among the path-integral-based methods, frREPIMD reaches a lower $\chi(t)$ value than PIMD and REPIMD, indicating improved quantum sampling efficiency.}
    \label{fig:1D_Code_DW_Fig_Chi_Conv}
\end{figure}

\autoref{fig:1D_Code_DW_Fig_Chi_Conv} shows the time evolution of the previously introduced convergence parameter $\chi$ [\autoref{eq:chi}]. For an ergodic simulation, $\chi$ vanishes in the long-time limit, and the faster it decays to zero, the more efficient the sampling. The enhanced-sampling methods clearly perform better, reaching values below $0.1\,\text{\AA}^{-1}$ within the simulation time. MD and PIMD, in contrast, remain trapped in one of the two basins for extended periods. PIMD still converges faster than MD: the delocalized ring polymer effectively smooths the free-energy landscape and thereby lowers the barrier, as also discussed by Peng \textit{et al.}~\cite{voth2014}. Among the enhanced-sampling methods, REMD, REPIMD, and frREPIMD initially converge comparably fast. After about four million time steps, however, REMD and frREPIMD level off at lower values of approximately $0.01\,\text{\AA}^{-1}$, whereas REPIMD remains at about $0.02\,\text{\AA}^{-1}$.

Fluctuation rescaling makes the acceptance criterion independent of the spring-energy contribution, which increases the exchange acceptance and thus the sampling efficiency. Since efficient diffusion through replica space is essential for temperature replica exchange, we compare the pairwise acceptance rates of REPIMD and frREPIMD in \autoref{tab:dw_acceptance_rates}. For all neighboring pairs, frREPIMD yields acceptance rates $2.2$ to $2.9$ times higher than REPIMD. Consistently, the average round-trip time (low$\,\rightarrow\,$high$\,\rightarrow\,$low) through temperature space decreases from $28.8\,\text{fs}$ for REPIMD to $4.6\,\text{fs}$ for frREPIMD. Both quantities were extracted from the recorded temperature-slot index of each trajectory. This explains the lower values of $\chi$ reached by frREPIMD. The more frequent exchanges cause configurations to visit the high-temperature replicas more often, where barrier crossings are frequent.

\begin{table}[htbp]
  \caption{Exchange Acceptance Rates (\%) for All Adjacent
    Temperature Slots of the Asymmetric Double Well (5 Replicas, 300--800\,K)}
  \label{tab:dw_acceptance_rates}
  \centering
  \small
  \setlength{\tabcolsep}{3pt}
  \begin{tabular*}{\columnwidth}{@{\extracolsep{\fill}}lcccc@{}}
    \toprule
    Method & $(0,1)$ & $(1,2)$ & $(2,3)$ & $(3,4)$ \\
    \midrule
    REPIMD   & 27.5 & 39.2 & 30.9 & 41.6 \\
    frREPIMD & 79.9 & 87.2 & 87.3 & 91.4 \\
    \bottomrule
  \end{tabular*}

  \par\smallskip
  \begin{minipage}{\columnwidth}
    \footnotesize\raggedright
    Temperature slots are indexed from 0 in order of increasing
    temperature. Each entry is the percentage of attempted exchanges
    accepted for the indicated pair of slots.
  \end{minipage}
\end{table}

\begin{figure}[htbp]
    \centering
    \includegraphics[width=3.25in]{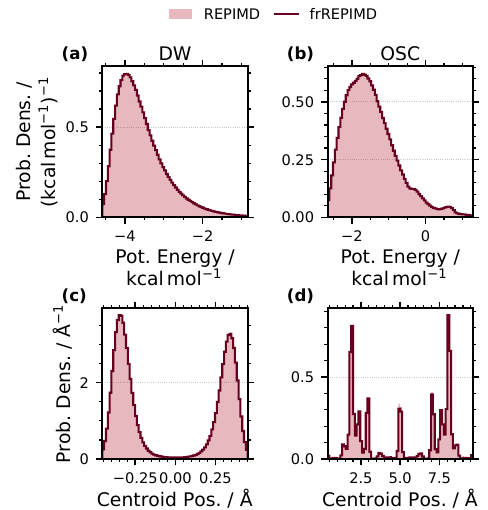}
    \caption{Probability density distributions of the potential energy (a,b) and centroid position (c,d) at $300\,\mathrm{K}$, for the asymmetric double well (DW; a,c) and the rugged multi-well potential (OSC; b,d), comparing REPIMD and frREPIMD. The close agreement between the two  distributions confirms that frREPIMD samples the correct equilibrium ensemble.}
    \label{fig:1D_Code_DW_OSC_Pot_Cent}
\end{figure}

Like REPIMD, the frREPIMD acceptance criterion fulfils detailed balance, so both methods sample the same stationary distribution in the limit of infinite simulation time. Within a finite simulation time, however, low acceptance rates slow down the exploration of phase space, and deviations from the equilibrium distribution may persist. To assess the agreement within the simulation time, \autoref{fig:1D_Code_DW_OSC_Pot_Cent} compares the potential-energy and centroid distributions of REPIMD and frREPIMD using the settings given above. For the asymmetric double well (a,c), the distributions of both methods agree closely. The centroid distribution (c) is bimodal, with the two peak heights reflecting the asymmetry of the potential. Quantitatively, the normalized Wasserstein-1 distances (see \autoref{sec:wasserstein}) between frREPIMD and REPIMD remain below $1\,\%$ of the standard deviation for both quantities (Table~S3). For the potential energy, the difference lies within the finite-sampling variations of the individual trajectories. For the centroid position, it is slightly larger than these variations, which we attribute to the slower redistribution of population between the two basins in REPIMD, to which the centroid distribution is more sensitive than the potential energy. Compared with the width of the distributions, this residual difference is negligible.

\subsubsection{Rugged Multi-Well Potential}
\label{sec:Rugged Multi-Well Potential}
The next benchmark is a rugged, symmetric potential-energy landscape constructed from a Fourier cosine series on the interval $0 \le x \le 10\,\text{\AA}$, following Peng \textit{et al.}~\cite{voth2014}:
\begin{equation}
V(x) =
\begin{cases}
\displaystyle \sum_{i=1}^{10} c_i \cos\left( \frac{i \pi x}{10} \right), & 0 \le x \le 5, \\[1em]
V(10 - x), & 5 < x \le 10 .
\end{cases}
\end{equation}
In practice, we did not evaluate this expression but represented the potential shown in Ref.~\citenum{voth2014} by a cubic spline fitted to its digitized plot. The splined potential is shown in Figure~S8 of the supplementary material (Sec.~S6), and its coefficients are provided with both codes~\cite{mohr_1d_remd_2026, mohr_frrepimd_2026}.
This potential features a series of minima separated by multiple barriers, the highest of which amounts to approximately $6.2\,\si{kcal\,mol^{-1}}$, or about $10\;k_\mathrm{B}T$ at $300\,\si{K}$, so that barrier crossings are rare on the timescale of classical MD. We therefore focus on REPIMD and frREPIMD, both run with 16 temperature replicas between $300\,\si{K}$ and $800\,\si{K}$ and 64 beads, for which the quantum kinetic energy, evaluated with the centroid-virial estimator, is converged to within $0.012\,\mathrm{kcal\,mol^{-1}\,atom^{-1}}$ at the lowest temperature (Figure~S6). As for the double well, the mass was set to that of a hydrogen atom, and all simulations were propagated for $2.5\,\si{ns}$ with a time step of $0.25\;\mathrm{fs}$. Temperature was also controlled with the PILE-L thermostat \cite{Ceriotti2010} and a time constant of $9.68\;\mathrm{fs}$. Exchange trials were attempted at every MD step using a nearest-neighbor even-odd scheme.

\begin{figure}[htbp]
    \centering
    \includegraphics[width=3.25in]{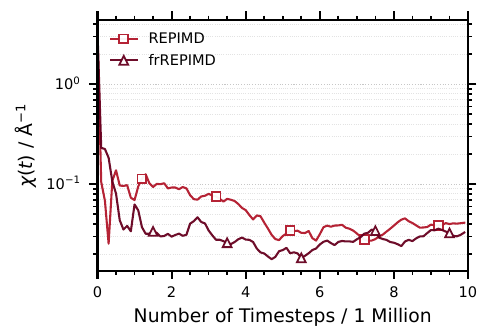}
    \caption{Convergence quantity $\chi(t)$ for the one-dimensional rugged multi-well potential over ten million simulation steps at $300\,\mathrm{K}$, comparing REPIMD and frREPIMD. frREPIMD reaches the plateau after about one million time steps, compared with about five million for REPIMD.}
    \label{fig:1D_Code_OSC_Chi_Conv}
\end{figure}

\autoref{fig:1D_Code_OSC_Chi_Conv} shows the convergence parameter $\chi$ [\autoref{eq:chi}] at \qty{300}{K}. In contrast to the double well, both methods eventually level off at similar values, but frREPIMD reaches this plateau about five times faster than REPIMD, indicating a faster redistribution of population among the minima. Consistently, frREPIMD yields higher acceptance rates for all neighboring pairs, exceeding $96\,\%$ compared with $80\,\%$ for REPIMD. Although the difference per pair is smaller than for the double well, it accumulates along the 16-replica ladder and reduces the average round-trip time through temperature space from $49.8\;\mathrm{fs}$ to $13.5\;\mathrm{fs}$. frREPIMD thus samples the landscape more efficiently, even in the presence of many metastable states. The potential-energy and centroid distributions of both methods (\autoref{fig:1D_Code_DW_OSC_Pot_Cent}(b,d)) also agree well. The normalized Wasserstein-1 distances (see \autoref{sec:wasserstein}) amount to $W_1^\ast = 0.6\,\%$ for the potential energy and $1.3\,\%$ for the centroid position and thus remain within the finite-sampling variations of the individual trajectories, which are comparatively large for the centroid position (Table~S3).

In summary, for both one-dimensional model potentials, frREPIMD achieves substantially higher exchange acceptance rates than REPIMD, which translates into a faster convergence towards the exact quantum Boltzmann distribution. At the same time, the potential-energy and centroid distributions of both methods agree closely, with differences that are within the finite-sampling variations, confirming that the fluctuation rescaling improves the sampling efficiency without altering the sampled ensemble.

\subsubsection{Benchmarking the i-PI implementation}
\label{sec:Verification with i-PI}
To verify our one-dimensional reference code and to make the method available for general systems, we implemented frREPIMD in the i-PI code~\cite{Litman2024}. The rescaling of coordinates and momenta and the acceptance criterion are identical to those of the one-dimensional code. The implementations differ only in how exchange pairs are chosen: the one-dimensional code alternates deterministically between the even and odd sets of neighboring pairs, whereas i-PI selects one of the two sets at random, and for conventional REPIMD, i-PI attempts exchanges between all pairs of replicas. These differences affect the round-trip times but not the sampled distributions. Notably, frREPIMD yields faster round trips even though it attempts only nearest-neighbor exchanges. Further implementation details are given in the supplementary material.

\begin{figure}[htbp]
    \centering
    \includegraphics[width=3.25in]{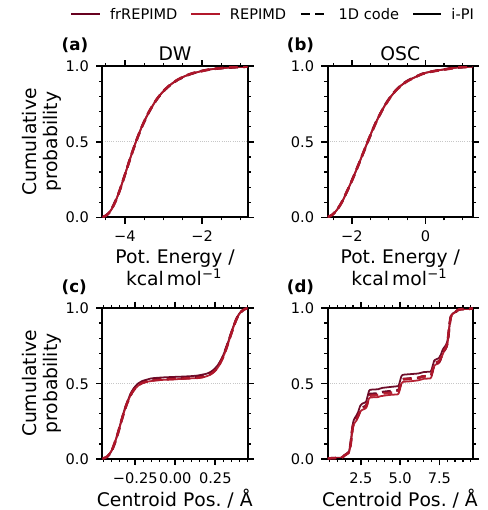}
    \caption{Cumulative distributions of the potential energy (a,b) and the centroid position (c,d) at $T = 300\,\mathrm{K}$ for the asymmetric double well (DW; a,c) and the rugged multi-well potential (OSC; b,d), obtained with REPIMD and frREPIMD using the one-dimensional reference code (dashed lines) and i-PI (solid lines). The corresponding normalized Wasserstein-1 distances $W_1^*$ are listed in Table~S3.}
    \label{fig:1D_vs_iPI_DW_OSC_PotentialEnergy_Centroid_ECDF}
\end{figure}

We ran REPIMD and frREPIMD simulations in i-PI for $625\,\mathrm{ps}$ with the same parameters as in the reference code. \autoref{fig:1D_vs_iPI_DW_OSC_PotentialEnergy_Centroid_ECDF} compares the cumulative distributions obtained with the one-dimensional code (dashed lines) and i-PI (solid lines). For the potential energy (a,b) and the double-well centroid position (c), they are virtually indistinguishable. For the same method, the normalized Wasserstein-1 distances between both codes amount to at most $0.5\,\%$ for the potential energy and $2.1\,\%$ for the double-well centroid position. The largest difference occurs for the centroid distribution of the rugged multi-well potential (d), where frREPIMD in i-PI assigns slightly more weight to the left half of the symmetric potential ($W_1^\ast = 5.9\,\%$). This is consistent with the slow redistribution of population between the many minima, combined with the shorter i-PI simulations started in the left half of the potential. For all methods and quantities, the distances between both codes remain smaller than the half-trajectory variations of the corresponding i-PI simulations (Table~S3), confirming that the i-PI implementation reproduces the results of the one-dimensional code within the finite-sampling variations.

\subsection{Single Water Molecule}
As a more realistic case, we simulated a single water molecule using the \texttt{pswater} potential \cite{Partridge1997AccurateWaterPES} as implemented in i-PI. Since an isolated water molecule has no relevant metastable states, this system does not test the enhanced sampling of barrier crossings. Instead, it tests whether frREPIMD samples the correct quantum distributions of a realistic molecule in a strongly quantum regime and whether it maintains efficient exchange for a large number of beads. We performed PIMD, REPIMD, and frREPIMD simulations for $50\,\mathrm{ps}$ with 512 beads, for which the quantum kinetic energy, evaluated with the centroid-virial estimator, is converged to within $0.115\,\mathrm{kcal\,mol^{-1}\,atom^{-1}}$ (Figure~S7), and a time step of $0.125\,\mathrm{fs}$. Temperature was controlled with the PILE-L thermostat \cite{Ceriotti2010} and a time constant of $100\;\mathrm{fs}$. REPIMD and frREPIMD employed the same ladder of 16 temperature replicas between $20\,\mathrm{K}$ and $400\,\mathrm{K}$. In REPIMD and frREPIMD, exchanges were attempted at each iteration using an all-pairs scheme and a mixed pairing scheme, respectively (see supplementary material, Sec. S2.2). The mixed scheme used nearest-neighbor, next-nearest-neighbor, and random pairing with probabilities of 65~\%, 5~\%, and 30~\%, respectively.

\begin{figure*}[!tp]
    \centering
    \includegraphics[width=6.5in]{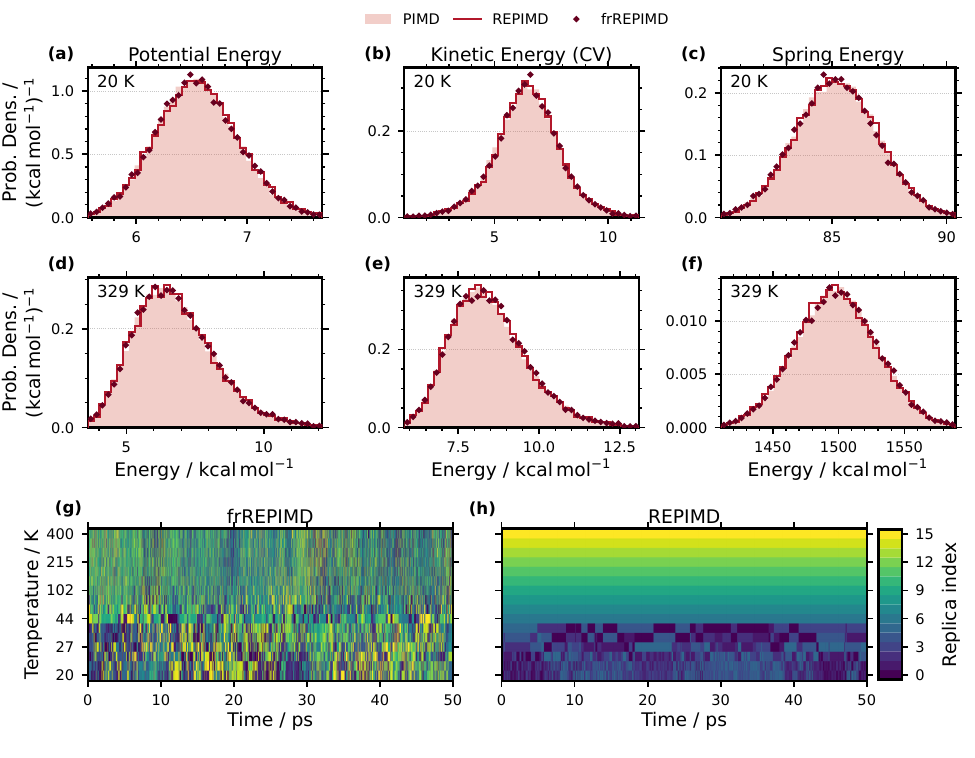}
    \caption{(a--f) Probability density distributions of the potential energy (a, d), the centroid-virial kinetic energy (b, e), and the spring energy (c,f) at $20\,\mathrm{K}$ (a--c) and $329\,\mathrm{K}$ (d--f). (g,h) Replica trajectories through temperature space for frREPIMD (g) and REPIMD (h) over $50\,\mathrm{ps}$. The 16 temperature slots span 20 to 400 K, with closer spacing at the low-temperature end. Color identifies the replica occupying each slot. Within each simulation, replica indices were assigned in order of increasing target temperature at MD step~30.}
    \label{fig:Single_H2O_Energies_Travelling_Replicas}
\end{figure*}

\autoref{fig:Single_H2O_Energies_Travelling_Replicas}(a--f) compares the distributions of the potential energy, the centroid-virial kinetic energy, and the spring energy at the lowest temperature of the ladder, $20\,\mathrm{K}$, and at $329\,\mathrm{K}$. Because of a purely numerical issue with the propagator, discussed in  the supplementary material (Sec.~S4.3), the $400~\mathrm{K}$ spring-energy distributions differed between frREPIMD and the reference simulations, whereas the potential and kinetic energy distributions closely agreed. We show here the  comparison at 329~K in \autoref{fig:Single_H2O_Energies_Travelling_Replicas}, which is not affected by the numerical instability. NQEs are pronounced at both 20~K and 329~K. The mean kinetic energy is approximately $6.4\,\mathrm{kcal\,mol^{-1}}$ at $20\,\mathrm{K}$ and $8.5\,\mathrm{kcal\,mol^{-1}}$ at $329\,\mathrm{K}$, compared with classical equipartition values of $0.18$ and $2.9\,\mathrm{kcal\,mol^{-1}}$, respectively. This excess reflects the contribution of intramolecular vibrational zero-point motion,\cite{Habershon2009CompetingQuantumEffects} which remains significant even at the higher temperature.

At both temperatures, the energy distributions sampled with frREPIMD closely agree with those from PIMD and REPIMD for all three quantities. The normalized Wasserstein-1 distances to both reference methods are below $3\,\%$ and comparable in magnitude to the distances between the two halves of individual trajectories (\autoref{tab:h2o_wasserstein}). This agreement supports the validity of the implementation, including at  the low-temperature case with 512 beads and strongly delocalized ring polymers.

\begin{table}[htbp]
  \caption{Normalized Wasserstein-1 Distances (\%) for a Single Water Molecule}
  \label{tab:h2o_wasserstein}
  \centering
  \small
  \setlength{\tabcolsep}{3pt}
  \begin{tabular}{@{}llccc@{}}
    \toprule
    $T\,/\,\mathrm{K}$ & Energy
      & \shortstack{frREPIMD\\vs PIMD}
      & \shortstack{frREPIMD\\vs REPIMD}
      & $W_{1,\mathrm{half}}^\ast$\textsuperscript{a} \\
    \midrule
    20  & Potential & 1.21 & 2.31 & 4.87 / 1.65 / 1.07 \\
        & Kinetic   & 2.35 & 1.68 & 1.70 / 1.78 / 3.52 \\
        & Spring    & 1.91 & 2.87 & 1.42 / 1.37 / 0.74 \\
    \midrule
    329 & Potential & 0.93 & 0.90 & 1.53 / 2.57 / 3.62 \\
        & Kinetic   & 1.97 & 1.39 & 1.25 / 1.55 / 0.62 \\
        & Spring    & 1.18 & 2.64 & 1.39 / 2.94 / 3.19 \\
    \bottomrule
  \end{tabular}

  \par\smallskip
  \begin{minipage}{\columnwidth}
    \footnotesize\raggedright
    \textsuperscript{a}$W_{1,\mathrm{half}}^\ast$ is the normalized
    distance between the energy distributions sampled in the first
    and second halves of the same trajectory. Values are listed in
    the order frREPIMD / REPIMD / PIMD. See
    \autoref{sec:wasserstein} for definitions and Table~S4 for all
    pairwise distances.
  \end{minipage}
\end{table}

The difference between the methods becomes most apparent in the replica trajectories through temperature space (\autoref{fig:Single_H2O_Energies_Travelling_Replicas}(g,h)), where the color encodes the replica index assigned at the start of the simulation (MD step~30). With frREPIMD (g), every temperature slot is visited by all replicas, and the replicas complete 22 round trips across the entire ladder within $50\,\mathrm{ps}$, with an average round-trip time of $17.9\,\mathrm{ps}$. With REPIMD (h), in contrast, exchanges occur only among the most closely spaced replicas at the lowest temperatures, whereas all other replicas remain in their initial slots throughout the simulation, and not a single round trip is completed. This reflects the spring-dominated acceptance of REPIMD, which requires a much finer temperature spacing than frREPIMD. The ladder used here is not optimized for either method; with an optimized ladder, such as one spaced uniformly in $T^{-1/2}$, frREPIMD may require even fewer replicas (see \autoref{sec: implementation}).

\subsection{Monolayer  Tantalum Disulfide}
To test whether fluctuation rescaling improves mixing along the
temperature ladder in a larger system, we applied frREPIMD to
monolayer TaS$_2$.

Quasi-freestanding 1H-TaS$_2$ develops a commensurate $3\times3$ charge-density wave (CDW) at low temperatures \cite{hall_environmental_2019, induced_2019}. Schobert \textit{et al.} tracked the loss of CDW order with increasing temperature through the characteristic peak in the static structure factor \cite{schobert_2024_lattice_downfolding}. The CDW phase transition in this material is known to happen at temperatures below $100$~K.  Capturing this phase transition in a reliable manner calls for an enhanced sampling method and for large supercells, in order to remove finite-size effects on the thermodynamic properties.

\begin{figure}[!htbp]
    \centering
    \includegraphics[width=3.25in]{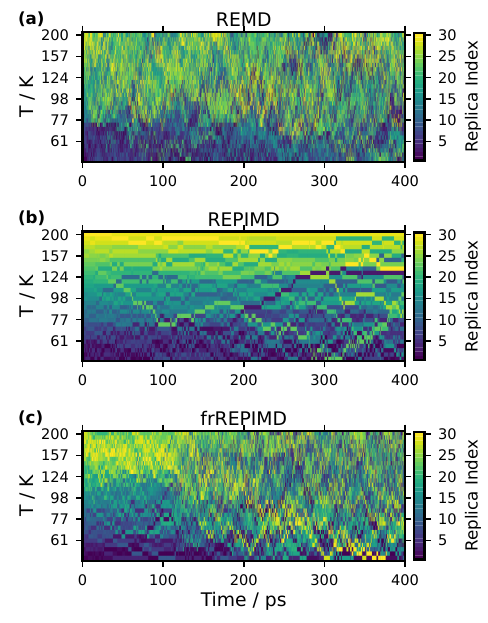}
    \caption{Replica trajectories through temperature space for REMD (a),
    REPIMD (b), and frREPIMD (c) over 400~ps. The 30 temperature slots span 50--200~K on an approximately geometric ladder, with $T_{k+1}/T_k \approx 1.049$ for most adjacent pairs. Color identifies the replica occupying each slot. Within each simulation, replica indices were assigned in order of increasing target temperature at MD step~30.}
    \label{fig:TaS2_Travelling_Replicas}
\end{figure}

Because the phase transition occurs at low temperatures, the importance of NQEs cannot be discarded. However, Schobert \textit{et al.} showed that in such a high-dimensional system like TaS$_2$, replica exchange becomes highly inefficient in the path-integral setting due to the large number of degrees of freedom introduced by the ring-polymer beads \cite{schobert_2024_lattice_downfolding}. This system therefore naturally reaches the regime in which the spring energy $S(\mathbf{q})$ dominates the acceptance criterion, leading to vanishing swap acceptance rates. This is precisely the problem that frREPIMD is designed to address, making 1H-TaS$_2$ supercells an ideal benchmark for our method.

We performed classical REMD, REPIMD, and frREPIMD simulations of an $18\times18$ supercell of TaS$_2$ for $400\,\mathrm{ps}$ each, using a time step of $4\;\mathrm{fs}$ and, for the path-integral simulations, $10$ beads. The temperature ladder consisted of $30$ replicas between $50\,\mathrm{K}$ and $200\,\mathrm{K}$, distributed geometrically. The downfolded lattice model that provides the forces for these simulations was taken from the Zenodo repository accompanying
the work of Schobert \textit{et al.},~\cite{schobert2023zenodo} and all computational settings follow that study, with two exceptions: we used $30$ instead of $26$ temperature replicas, and we thermostatted the REPIMD and frREPIMD simulations with the PILE-L instead of the PILE-G thermostat~\cite{Ceriotti2010}. The classical REMD simulations used a stochastic velocity rescaling thermostat (SVR) ~\cite{bussi2007canonical}. For both SVR and the centroid mode of PILE-L, the time constant was $100\;\mathrm{fs}$. Exchanges were attempted between successive MD steps, using an all-pairs scheme for REMD and REPIMD and a nearest-neighbor/random-pair scheme for frREPIMD. We selected a random pairing probability of 60~\% and a nearest-neighbor pairing probability of 40~\% (see supplementary material, Sec.~S2.2).

\autoref{fig:TaS2_Travelling_Replicas} shows the replica trajectories through temperature space for all three methods. In the classical setting (a), where the spring-energy contribution is absent, replica exchange remains efficient even in this high-dimensional system, and replicas complete round trips across the temperature ladder. In the path-integral setting (b), by contrast, exchanges are suppressed, in agreement with the observations of Schobert \textit{et al.} \cite{schobert_2024_lattice_downfolding}, and not a single round trip is completed within the simulation time. This is quantitatively consistent with \autoref{delta_s}. For the geometric temperature
ladder used here, $T_{k+1}/T_k\approx1.049$. The total number of internal ring polymer modes with $N_\mathrm{at}=972$ and $P=10$ is 26244. Therefore, \autoref{delta_s} gives
$\langle\Delta_S\rangle\approx30$ for neighboring replicas, corresponding to an
average acceptance probability of at most $\approx10^{-4}$.
Keeping $\langle\Delta_S\rangle$ of order one would instead require
$T_{k+1}/T_k-1$ to be below $1 \times 10^{-2}$, corresponding to at least 160 replicas for the same
temperature range. With frREPIMD, see panel (c), replicas explore a broader range of temperatures than with REPIMD. In particular, within 400\,ps, seven frREPIMD replicas visited both the lowest and the highest temperature of the ladder, compared with none of the 30 REPIMD replicas. As summarized in \autoref{tab:tas2-replica-visits}, nearly twice as many distinct replicas visited a given temperature slot on average with frREPIMD as with REPIMD. The improvement in mixing was most pronounced at the hot end of the ladder, consistent with the expected greater benefit of fluctuation rescaling at higher temperatures, as discussed in \autoref{sec: implementation}. Using a uniformly distributed $T^{-1/2}$ temperature ladder in frREPIMD would further improve the mixing at the low temperature end.

\begin{table}[htbp]
  \caption{Distinct Replicas Visiting Temperature Slots during the
    400~ps TaS$_2$ Simulations}
  \label{tab:tas2-replica-visits}
  \centering
  \small
  \setlength{\tabcolsep}{3pt}
  \begin{tabular*}{\columnwidth}{@{\extracolsep{\fill}}lrrrrrr@{}}
    \hline
    & \multicolumn{2}{c}{All slots\textsuperscript{a}}
    & \multicolumn{4}{c}{Selected temperatures (K)} \\
    \cline{2-3}\cline{4-7}
    Method & Mean & Min--max & 50 & 97.57 & 149.64 & 200 \\
    \hline
    REMD     & 27.6 & 22--30 & 22 & 30 & 28 & 25 \\
    REPIMD   & 13.6 &  3--18 & 13 & 14 & 10 &  3 \\
    frREPIMD & 24.4 & 13--29 & 13 & 28 & 26 & 23 \\
    \hline
  \end{tabular*}

  \par\smallskip
  \begin{minipage}{\columnwidth}
    \footnotesize\raggedright
    \textsuperscript{a}Each replica that occupied a temperature slot
    during the simulation was counted once for that slot, including
    the replica present at the start. Mean is the average of these
    counts across all 30 slots. Min--max gives the smallest and largest
    counts across those slots.
  \end{minipage}
\end{table}

\section{Conclusion}
\label{sec:conclusion}
We have introduced frREPIMD, which removes the dependence of the replica-exchange efficiency on the number of ring-polymer beads that limits REPIMD at low temperatures. In conventional REPIMD, the ring-polymer spring energy enters the acceptance criterion without being rescaled, so that the internal ring-polymer modes act as additional degrees of freedom, and the number of temperature replicas needed to maintain a given acceptance rate over a fixed temperature range grows approximately as $\sqrt{P}$. In analogy to the momentum rescaling in REMD, frREPIMD rescales the bead fluctuations around the centroid upon exchange while leaving the centroid unchanged. This rescaling renders the spring energy invariant, conserves the phase-space volume of the exchanged pair, and yields an acceptance criterion that depends only on potential energies at the original and rescaled bead positions. To first order, the exchange is then controlled by the fluctuations of the centroid-virial instead of the primitive energy estimator, so that the required temperature spacing no longer depends on $P$, but only on the physical fluctuations of the potential and quantum kinetic energies.

We validated frREPIMD on systems of increasing complexity. For the one-dimensional model potentials, it more than doubled the average acceptance rate of the asymmetric double well and shortened the round-trip time by a factor of about six. For the rugged multi-well potential, the round-trip time decreased by a factor of nearly four. In both cases, frREPIMD sampled the same equilibrium distributions as REPIMD within the finite-sampling variations. The implementation in i-PI reproduces the sampled distributions of the reference code. For a single water molecule and for a 972-atom TaS$_2$ monolayer, REPIMD with the same temperature ladder did not complete a single round trip, whereas frREPIMD restored efficient exchange across the entire temperature range for the water molecule and substantially improved replica mixing for TaS$_2$, where replicas starting at the highest temperatures reached the lowest one.

These gains come at the cost of $2P$ additional potential-energy evaluations per attempted pair exchange, which makes frREPIMD up to about twice as expensive as REPIMD at fixed numbers of replicas and beads, when exchanges are attempted at every MD step. This overhead decreases for less frequent exchange attempts and can be outweighed by the reduced number of replicas once the number of beads exceeds the break-even point estimated in Sec.~\ref{sec: implementation}. REPIMD may therefore remain the more efficient choice when the whole temperature range is high enough that few beads are needed, whereas frREPIMD is advantageous when low temperature replicas are needed, where NQEs are large and many beads are required.
Because the fluctuations of the centroid-virial estimator relative to $k_BT$ grow as the temperature decreases, frREPIMD also benefits from a temperature ladder that is denser at low temperatures than the commonly used geometric one. This choice, as we recommend in this paper, can further reduce the required number of replicas.

By restoring efficient exchange in the regime where NQEs are most relevant, frREPIMD makes replica exchange practical for PIMD simulations of low-temperature phase transitions, such as CDW transitions in low-dimensional van der Waals  materials, phase transitions in hydrogen-bonded ferroelectrics and superconducting hydrides, and the phase behavior of ice. Because the volume-conserving rescaling requires the same number of beads for all replicas, extending the method to temperature-dependent numbers of beads, which would require a dimension-changing exchange move, could further reduce its cost and is a natural direction for future work.

\section*{Supplementary Material}
Derivation of the fluctuation-rescaled acceptance criterion; statistics of the spring-energy contribution to the conventional criterion; first-order expansion in terms of the primitive and centroid-virial energy estimators; single-harmonic-mode estimates of the break-even number of beads and of the temperature ladder; implementation details of the one-dimensional code and of i-PI; timing benchmarks; Wasserstein-1 distances for the one-dimensional potentials and the single water molecule; discussion on spring energy deviation for water at 400\,K; bead-convergence tests; splined rugged multi-well potential

\section*{Author Declarations}
\subsection*{Conflict of Interest}

The authors have no conflict of interest to disclose.

\subsection*{Author Contributions}
M.R. conceptualized and designed the project and developed the theory. J.-N.M. implemented the novel criterion in the one-dimensional framework and in i-PI and conducted the simulations under the supervision of M.R. and S.S. J.-N.M. and M.R. analyzed the results. J.-N.M. wrote the first version of the manuscript. M.R., S.S., and J.-N.M. edited the manuscript.

\section*{Data Availability}
The input files and structures, as well as analysis scripts and the software underlying the findings of this study will be deposited in the Zenodo repository under DOI \href{https://doi.org/10.5281/zenodo.23087752}{10.5281/zenodo.23087752}~\cite{zenodo_2026} upon publication of the manuscript. The softwares are available on GitHub \cite{mohr_1d_remd_2026, mohr_frrepimd_2026}. The simulation outputs are available upon reasonable request.

\bibliography{bibliography}

\end{document}

\maketitle
\clearpage

\section{Detailed Derivation}
\subsection{Fluctuation-Rescaled Acceptance Criterion}
We start from the factorized form of the generalized weight,
\begin{equation}
\begin{aligned}
    W_{\mathrm{PIREM}}(\mathbf{X})&=W_{\mathrm{PIREM},K}(\mathbf{X})\times W_{\mathrm{PIREM},S}(\mathbf{X})\times W_{\mathrm{PIREM},V}(\mathbf{X})\\
    &=\exp{\left\{ -\sum_{i=1}^{N}\frac{\beta_{m(i)}}{P} \sum_{u=1}^{P}\left[ \frac{(\mathbf{p}^{[i]}_u)^2}{2M}\right]\right\}}\times \\&\phantom{=}\exp{\left\{ -\sum_{i=1}^{N}\frac{\beta_{m(i)}}{P} \sum_{u=1}^{P}\left[\frac{1}{2}M\omega_{P,m(i)}^2(\mathbf{q}^{[i]}_{u+1}-\mathbf{q}_u^{[i]})^2\right]\right\}}\times\\ &\phantom{=}\exp{\left\{ -\sum_{i=1}^{N}\frac{\beta_{m(i)}}{P} \sum_{u=1}^{P}\left[V(\mathbf{q}^{[i]}_u)\right]\right\}}\,,
\end{aligned}
\label{eq:WPIREM}
\end{equation}
with $\omega_{P,m(i)} = P/(\beta_{m(i)}\hbar)$, and $P$ the number of bead replicas, consistent with the PIMD Hamiltonian in the main text. $N$ is the number of temperature replicas. Now consider a pair of replicas $i,j$ at temperatures $T_m, T_n$, respectively, which are subject to exchange. As stated in the main text, detailed balance requires
\begin{equation}
    W_{\mathrm{PIREM}}(\mathbf{X})\, w(\mathbf{X} \rightarrow \mathbf{Y}) = W_{\mathrm{PIREM}}(\mathbf{Y})\, w(\mathbf{Y} \rightarrow \mathbf{X})\,,
\end{equation}
where the state $\mathbf{Y}$ is obtained from $\mathbf{X}$ by the momentum rescaling of conventional replica exchange \cite{Sugita1999} combined with a rescaling of the bead fluctuations:
\begin{equation}
\begin{aligned}
    \mathbf{x}_m^{[i]} &\equiv \left( \mathbf{q}^{[i]}, \mathbf{p}^{[i]} \right)_m
    &&\rightarrow\quad \mathbf{x}_n^{[i]'} \equiv \left( \mathbf{q}^{[i]'}, \mathbf{p}^{[i]'} \right)_n, \\
    \mathbf{x}_n^{[j]} &\equiv \left( \mathbf{q}^{[j]}, \mathbf{p}^{[j]} \right)_n
    &&\rightarrow\quad \mathbf{x}_m^{[j]'} \equiv \left( \mathbf{q}^{[j]'}, \mathbf{p}^{[j]'} \right)_m\,.
\end{aligned}
\end{equation}

With the momentum rescaling, $\mathbf p^{[i]\prime}=\sqrt{T_n/T_m}\,\mathbf p^{[i]}$ and $\mathbf p^{[j]\prime}=\sqrt{T_m/T_n}\,\mathbf p^{[j]}$\cite{Sugita1999}, the kinetic contribution satisfies $\beta_n K_P(\mathbf p^{[i]\prime})=\beta_m K_P(\mathbf p^{[i]})$ and $\beta_m K_P(\mathbf p^{[j]\prime})=\beta_n K_P(\mathbf p^{[j]})$, so that $W_{\mathrm{PIREM},K}(\mathbf Y)/W_{\mathrm{PIREM},K}(\mathbf X)=1$. In conventional REPIMD, the bead coordinates are not modified, $\mathbf q^{[i]\prime}=\mathbf q^{[i]}$ and $\mathbf q^{[j]\prime}=\mathbf q^{[j]}$, but the spring term of each configuration must be evaluated at its new temperature. With $S_m(\mathbf q)\equiv S(\mathbf q;\beta_m)$, this gives the conventional acceptance exponent
\begin{equation}
\begin{aligned}
\Delta &= \beta_n\left[V_P(\mathbf q^{[i]})+S_n(\mathbf q^{[i]})\right]+\beta_m\left[V_P(\mathbf q^{[j]})+S_m(\mathbf q^{[j]})\right]\\
&\phantom{=}-\beta_m\left[V_P(\mathbf q^{[i]})+S_m(\mathbf q^{[i]})\right]-\beta_n\left[V_P(\mathbf q^{[j]})+S_n(\mathbf q^{[j]})\right]\\
&=(\beta_n-\beta_m)\left[V_P(\mathbf q^{[i]})-V_P(\mathbf q^{[j]})-\frac{\beta_m}{\beta_n}S_m(\mathbf q^{[i]})+\frac{\beta_n}{\beta_m}S_n(\mathbf q^{[j]})\right],
\end{aligned}
\label{eq:conventional}
\end{equation}
where the last line follows from $S_n(\mathbf q)=(\beta_m/\beta_n)^2S_m(\mathbf q)$, since $\omega_{P,m}\propto 1/\beta_m$. The spring contribution therefore does not cancel and enters with a sign opposite to that of the potential energy.

In frREPIMD, we instead require the spring term to be invariant under replica exchange, so that the following condition must be fulfilled:
\begin{equation}
    \frac{W_{\mathrm{PIREM,S}}(\mathbf{Y})}{W_{\mathrm{PIREM,S}}(\mathbf{X})}=1\,.
\end{equation}
From this condition, the spring contribution of the exchanged pair must obey
\begin{equation}
\beta_n S_n\!\left(\mathbf{q}^{[i]\prime}\right)
+
\beta_m S_m\!\left(\mathbf{q}^{[j]\prime}\right)
=
\beta_m S_m\!\left(\mathbf{q}^{[i]}\right)
+
\beta_n S_n\!\left(\mathbf{q}^{[j]}\right)
\,.
\end{equation}
Inserting the explicit form of the ring-polymer spring term, where the common prefactor $1/P$ cancels on both sides and is omitted in the following, gives
\begin{equation}
\begin{aligned}
&\beta_n \sum_{u=1}^{P} \frac{1}{2} M \omega_{P,n}^{2}
\left( \mathbf{q}_{u+1}^{[i]\prime} - \mathbf{q}_{u}^{[i]\prime} \right)^2
+
\beta_m \sum_{u=1}^{P} \frac{1}{2} M \omega_{P,m}^{2}
\left( \mathbf{q}_{u+1}^{[j]\prime} - \mathbf{q}_{u}^{[j]\prime} \right)^2
\\
&=
\beta_m \sum_{u=1}^{P} \frac{1}{2} M \omega_{P,m}^{2}
\left( \mathbf{q}_{u+1}^{[i]} - \mathbf{q}_{u}^{[i]} \right)^2
+
\beta_n \sum_{u=1}^{P} \frac{1}{2} M \omega_{P,n}^{2}
\left( \mathbf{q}_{u+1}^{[j]} - \mathbf{q}_{u}^{[j]} \right)^2
\,.
\end{aligned}
\end{equation}
To construct a transformation that leaves the centroid position unchanged while modifying only the internal ring-polymer fluctuations, each bead coordinate is decomposed as
\begin{equation}
\mathbf q_u^{[i]} =
\bar{\mathbf q}^{[i]} + \delta \mathbf q_u^{[i]},
\qquad
\bar{\mathbf q}^{[i]} =
\frac{1}{P} \sum_{u=1}^{P} \mathbf q_u^{[i]},
\qquad
\sum_{u=1}^{P} \delta \mathbf q_u^{[i]} = 0 .
\end{equation}
Since the spring term depends only on differences between neighboring beads, the centroid contribution cancels,
\begin{equation}
\mathbf q_{u+1}^{[i]} - \mathbf q_u^{[i]}
=
\delta \mathbf q_{u+1}^{[i]} - \delta \mathbf q_u^{[i]} .
\end{equation}
We therefore define the transformed coordinates by scaling only the internal fluctuations,
\begin{equation}
\mathbf q_u^{[i]\prime}
=
\bar{\mathbf q}^{[i]}
+
\alpha_{m\rightarrow n}
\delta \mathbf q_u^{[i]},
\qquad
\mathbf q_u^{[j]\prime}
=
\bar{\mathbf q}^{[j]}
+
\alpha_{n\rightarrow m}
\delta \mathbf q_u^{[j]} .
\end{equation}
Consequently, the bead differences transform as
\begin{equation}
\mathbf q_{u+1}^{[i]\prime} - \mathbf q_u^{[i]\prime}
=
\alpha_{m\rightarrow n}
\left(
\mathbf q_{u+1}^{[i]} - \mathbf q_u^{[i]}
\right),
\qquad
\mathbf q_{u+1}^{[j]\prime} - \mathbf q_u^{[j]\prime}
=
\alpha_{n\rightarrow m}
\left(
\mathbf q_{u+1}^{[j]} - \mathbf q_u^{[j]}
\right).
\end{equation}
Substitution into the spring-term invariance condition yields
\begin{equation}
\begin{aligned}
&\beta_n \alpha_{m\rightarrow n}^{2}
\sum_{u=1}^{P}
\frac{1}{2} M \omega_{P,n}^{2}
\left( \mathbf q_{u+1}^{[i]} - \mathbf q_u^{[i]} \right)^2
+
\beta_m \alpha_{n\rightarrow m}^{2}
\sum_{u=1}^{P}
\frac{1}{2} M \omega_{P,m}^{2}
\left( \mathbf q_{u+1}^{[j]} - \mathbf q_u^{[j]} \right)^2
\\
&=
\beta_m
\sum_{u=1}^{P}
\frac{1}{2} M \omega_{P,m}^{2}
\left( \mathbf q_{u+1}^{[i]} - \mathbf q_u^{[i]} \right)^2
+
\beta_n
\sum_{u=1}^{P}
\frac{1}{2} M \omega_{P,n}^{2}
\left( \mathbf q_{u+1}^{[j]} - \mathbf q_u^{[j]} \right)^2 .
\end{aligned}
\end{equation}
Since the scaling factors are taken to be configuration independent and the equality must hold for arbitrary, independent configurations, the prefactors of the two spring contributions must be equal separately. This gives
\begin{equation}
\beta_n \alpha_{m\rightarrow n}^{2} \omega_{P,n}^{2}
=
\beta_m \omega_{P,m}^{2},
\qquad
\beta_m \alpha_{n\rightarrow m}^{2} \omega_{P,m}^{2}
=
\beta_n \omega_{P,n}^{2}.
\end{equation}
Thus, the required scaling factors are
\begin{equation}
\alpha_{m\rightarrow n}
=
\sqrt{
\frac{\beta_m \omega_{P,m}^{2}}
{\beta_n \omega_{P,n}^{2}}
},
\qquad
\alpha_{n\rightarrow m}
=
\sqrt{
\frac{\beta_n \omega_{P,n}^{2}}
{\beta_m \omega_{P,m}^{2}}
}.
\end{equation}
Using \(\omega_{P,m}=P/(\beta_m\hbar)\), this simplifies to
\begin{equation}
\alpha_{m\rightarrow n}
=
\sqrt{\frac{\beta_n}{\beta_m}}
=
\sqrt{\frac{T_m}{T_n}},
\qquad
\alpha_{n\rightarrow m}
=
\sqrt{\frac{\beta_m}{\beta_n}}
=
\sqrt{\frac{T_n}{T_m}} .
\end{equation}
The rescaled bead coordinates are therefore
\begin{equation}
\label{eq:rescaling}
\mathbf q_u^{[i]\prime}
=
\bar{\mathbf q}^{[i]}
+
\sqrt{\frac{T_m}{T_n}}
\left(
\mathbf q_u^{[i]} - \bar{\mathbf q}^{[i]}
\right),
\qquad
\mathbf q_u^{[j]\prime}
=
\bar{\mathbf q}^{[j]}
+
\sqrt{\frac{T_n}{T_m}}
\left(
\mathbf q_u^{[j]} - \bar{\mathbf q}^{[j]}
\right).
\end{equation}
As the kinetic and spring contributions are invariant under the combined momentum and bead-fluctuation rescaling, only the physical potential energy contributes to the acceptance probability. Since the bead coordinates are modified during the exchange, the potential energy has to be evaluated before and after the coordinate transformation. The resulting detailed-balance ratio is
\begin{equation}
\begin{aligned}
\frac{w(\mathbf X \rightarrow \mathbf Y)}
     {w(\mathbf Y \rightarrow \mathbf X)}
&=
\exp\left\{
-\left[
\beta_n \left( V_P(\mathbf q^{[i]\prime}) - V_P(\mathbf q^{[j]}) \right)
+
\beta_m \left( V_P(\mathbf q^{[j]\prime}) - V_P(\mathbf q^{[i]}) \right)
\right]
\right\}
\\
&= \exp(-\Delta') \,.
\end{aligned}
\label{frREPIMD}
\end{equation}

For a move generated by a deterministic transformation, $\mathbf Y=\Phi(\mathbf X)$, rather than by a pure exchange, the right-hand side of the detailed-balance condition stated above in general carries the Jacobian factor $|\det(\partial\Phi/\partial\mathbf X)|$, i.e., the factor by which $\Phi$ changes the phase-space volume. Since $\alpha_{m\rightarrow n}\alpha_{n\rightarrow m}=1$ and the momentum scaling factors are likewise reciprocal, applying $\Phi$ twice recovers $\mathbf X$, so that the reverse move $\mathbf Y\rightarrow\mathbf X$ is generated by the same transformation. For each replica, the rescaling multiplies the $3N_\mathrm{at}(P-1)$ fluctuation coordinates by $\alpha$, leaves the $3N_\mathrm{at}$ centroid coordinates unchanged, and multiplies all $3N_\mathrm{at}P$ momenta by $\sqrt{T_n/T_m}$ or $\sqrt{T_m/T_n}$, where $N_\mathrm{at}$ is the number of atoms. Hence
\begin{equation}
\left|\det\frac{\partial\Phi}{\partial\mathbf X}\right|
=\left(\alpha_{m\rightarrow n}\,\alpha_{n\rightarrow m}\right)^{3N_\mathrm{at}(P-1)}
\left(\sqrt{\frac{T_n}{T_m}}\sqrt{\frac{T_m}{T_n}}\right)^{3N_\mathrm{at}P}=1\,,
\end{equation}
and \autoref{frREPIMD} requires no Jacobian correction; the same holds for the conventional criterion, \autoref{eq:conventional}, where only the momenta are rescaled. This compensation requires both replicas to have the same number of beads, which is why the same $P$ is used at all temperatures.

\subsection{Spring-Energy Contribution to the Conventional Acceptance}
\label{sec:si_spring}
With $N_\mathrm{dof}=3N_\mathrm{at}$, $f\equiv N_\mathrm{dof}(P-1)$, and $r\equiv\beta_m/\beta_n$,
the spring part of the conventional acceptance exponent [\autoref{eq:conventional};
Eq.~(4) of the main text] is
\begin{equation}
  \Delta_S=(r-1)\,\beta_m S_m^{[i]}+(r^{-1}-1)\,\beta_n S_n^{[j]} .
\end{equation}
For spring-dominated, harmonic internal modes, diagonalizing the spring term in
normal-mode coordinates gives, for each replica,
\begin{equation}
  \beta S=\frac12\sum_{l=1}^{f}y_l^2 ,
\end{equation}
where the $y_l$ are independent and normally distributed with zero mean and unit
variance. The reduced spring energy therefore follows a Gamma distribution,
\begin{equation}
  p(\beta S)=\frac{(\beta S)^{f/2-1}\,e^{-\beta S}}{\Gamma(f/2)} ,\qquad \beta S\ge0 ,
\end{equation}
where $\Gamma$ is the gamma function. Its mean and variance are
$\langle\beta S\rangle=\mathrm{Var}(\beta S)=f/2$
(modes dominated by the physical potential are neglected). For two independent replicas,
\begin{align}
  \langle\Delta_S\rangle &=\frac f2\left[(r-1)+(r^{-1}-1)\right]
     =\frac f2\,\frac{(r-1)^2}{r}=\frac f2\,\frac{(\beta_n-\beta_m)^2}{\beta_n\beta_m} ,\\
  \mathrm{Var}(\Delta_S) &=\frac f2\left[(r-1)^2+(r^{-1}-1)^2\right]
     =\left(r+r^{-1}\right)\langle\Delta_S\rangle\simeq2\langle\Delta_S\rangle .
\end{align}
As a sum of $f$ independent terms, $\Delta_S$ is approximately Gaussian for large $f$.
For a normally distributed $\Delta$ with mean $\mu$ and variance $\sigma^2=2\mu$, and $\Phi$ the standard
normal cumulative distribution function,
\begin{equation}
  \left\langle\min\left(1,e^{-\Delta}\right)\right\rangle
  =\Phi\!\left(-\frac{\mu}{\sigma}\right)+e^{-\mu+\sigma^2/2}\,
   \Phi\!\left(\frac{\mu-\sigma^2}{\sigma}\right)
  =2\,\Phi\!\left(-\sqrt{\mu/2}\right)
  =\mathrm{erfc}\!\left(\frac{\sqrt{\mu}}{2}\right).
\end{equation}
Requiring $\langle\Delta_S\rangle\lesssim1$, i.e., an acceptance of at least
$\mathrm{erfc}(1/2)\approx0.48$ from the spring term alone, gives
\begin{equation}
  \frac{(T_n-T_m)^2}{T_nT_m}\lesssim\frac2f ,
\end{equation}
and for a geometric ladder with ratio $\rho=T_{k+1}/T_k$ spanning
$[T_\mathrm{min},T_\mathrm{max}]$,
\begin{equation}
  N-1=\frac{\ln(T_\mathrm{max}/T_\mathrm{min})}{\ln\rho}
  \simeq\sqrt{\frac f2}\,\ln\frac{T_\mathrm{max}}{T_\mathrm{min}}\;\propto\;\sqrt{P}.
\end{equation}

\subsection{First-Order Expansion: Primitive and Centroid-Virial Estimators}
\label{sec:si_firstorder}
Let $\Delta\beta\equiv\beta_n-\beta_m$ and $V_P^{[i]}\equiv V_P(\mathbf q^{[i]})$.
Since $\beta_m/\beta_n=1+\mathcal{O}(\Delta\beta)$, the second line of
\autoref{eq:conventional} gives
\begin{equation}
  \Delta=\Delta\beta\left(E_\mathrm{prim}^{[i]}-E_\mathrm{prim}^{[j]}\right)+\mathcal{O}(\Delta\beta^2),
  \qquad
  E_\mathrm{prim}\equiv\frac{N_\mathrm{dof}P}{2\beta}-S+V_P ,
\end{equation}
where the configuration-independent term $N_\mathrm{dof}P/(2\beta)$ contributes only at
$\mathcal{O}(\Delta\beta^2)$. For frREPIMD,
$\alpha_{m\rightarrow n}=1+\Delta\beta/(2\beta_m)+\mathcal{O}(\Delta\beta^2)$ and
$\alpha_{n\rightarrow m}=1-\Delta\beta/(2\beta_n)+\mathcal{O}(\Delta\beta^2)$, so that
\begin{equation}
  \tilde V_P^{[i]}=V_P^{[i]}+\left(\alpha_{m\rightarrow n}-1\right)G^{[i]}+\mathcal{O}(\Delta\beta^2),
  \qquad
  G\equiv\frac1P\sum_{u=1}^{P}\delta\mathbf q_u\cdot\nabla V(\mathbf q_u),
\end{equation}
and analogously for replica $j$. Inserting into \autoref{frREPIMD},
\begin{align}
  \Delta'&=\Delta\beta\left(V_P^{[i]}-V_P^{[j]}\right)
          +\beta_n\left(\tilde V_P^{[i]}-V_P^{[i]}\right)
          +\beta_m\left(\tilde V_P^{[j]}-V_P^{[j]}\right)
         =\Delta\beta\left(E_\mathrm{cv}^{[i]}-E_\mathrm{cv}^{[j]}\right)+\mathcal{O}(\Delta\beta^2),\\
  E_\mathrm{cv}&\equiv\frac{N_\mathrm{dof}}{2\beta}+V_P+\frac{G}{2} .
\end{align}
Both criteria are exact Metropolis criteria for volume-preserving involutions, so that
$\langle e^{-\Delta}\rangle=1$. For approximately Gaussian $\Delta$ this implies
$\langle\Delta\rangle=\mathrm{Var}(\Delta)/2$, and to first order
$\mathrm{Var}(\Delta)\simeq\Delta\beta^2\left[\mathrm{Var}_m(E)+\mathrm{Var}_n(E)\right]$.
Hence
\begin{equation}
  \left\langle\min\left(1,e^{-\Delta}\right)\right\rangle\simeq
  \mathrm{erfc}\!\left(\frac{|\Delta\beta|\,\bar\sigma_E}{2}\right),\qquad
  \bar\sigma_E^2=\frac{\mathrm{Var}_m(E)+\mathrm{Var}_n(E)}{2},
\end{equation}
with $E=E_\mathrm{prim}$ for REPIMD and $E=E_\mathrm{cv}$ for frREPIMD. Both estimators
have the same mean, but the variance of $E_\mathrm{prim}$ grows linearly with $P$,
whereas that of $E_\mathrm{cv}$ converges~\cite{Herman1982, CaoBerne1989}.

\subsection{Estimations for a Single Harmonic Mode}
\label{sec:si_harmonic}
For a single harmonic degree of freedom with frequency $\omega$ and $x\equiv\beta\hbar\omega$,
the ring-polymer normal modes $k=0,\dots,P-1$ have frequencies
\begin{equation}
  \omega_k^2=\omega^2\left(1+w_k^2\right),\qquad w_k=\frac{2P}{x}\sin\frac{\pi k}{P},
\end{equation}
and their reduced energies $X_k=y_k^2/2$ are independent, with $y_k$ normally distributed with zero mean and unit variance, so that
$\mathrm{Var}(X_k)=1/2$. Up to configuration-independent constants,
\begin{equation}
  \beta E_\mathrm{prim}=\sum_{k=0}^{P-1}\frac{1-w_k^2}{1+w_k^2}\,X_k ,\qquad
  \beta E_\mathrm{cv}=X_0+\sum_{k=1}^{P-1}\frac{2}{1+w_k^2}\,X_k ,
\end{equation}
so that
\begin{align}
  \mathrm{Var}(\beta E_\mathrm{prim})&=\frac12\sum_{k=0}^{P-1}\left(\frac{1-w_k^2}{1+w_k^2}\right)^2
     \;\simeq\;\frac P2\quad(P\gg x),\\
  \mathrm{Var}(\beta E_\mathrm{cv})&=\frac12\left[1+4\sum_{k=1}^{P-1}\frac{1}{\left(1+w_k^2\right)^2}\right]
     \;\xrightarrow{P\to\infty}\;\frac12\left[x\coth\frac x2+\frac{x^2}{2}\,\mathrm{csch}^2\frac x2-3\right],
\end{align}
where the latter tends to $1/2$ for $x\to0$ and to $(x-3)/2$ for $x\gg1$.

According to \autoref{sec:si_firstorder}, the number of replicas
needed for a given acceptance scales as $\bar\sigma_E$. With exchanges attempted every
$n_\mathrm{s}$ MD steps, frREPIMD costs a factor $1+(N-1)/(Nn_\mathrm{s})\simeq1+n_\mathrm{s}^{-1}$
more per MD step than REPIMD at equal $N$ [Eq.~(12) of the main text]. Locally, frREPIMD
therefore breaks even when
\begin{equation}
  \frac{\mathrm{Var}(\beta E_\mathrm{prim})}{\mathrm{Var}(\beta E_\mathrm{cv})}=\left(1+n_\mathrm{s}^{-1}\right)^2 .
\end{equation}
For $\tilde\nu=1700$~cm$^{-1}$, this gives $P\approx600$ at 20~K and $P\approx29$ at 300~K
for $n_\mathrm{s}=1$, and $P\approx260$ and $P\approx14$ for $n_\mathrm{s}=10$.

Equal acceptance between neighboring replicas requires
$|\Delta\beta|\,\bar\sigma_E$ to be constant. For REPIMD at fixed $P$,
$\mathrm{Var}(E_\mathrm{prim})=\mathrm{Var}(\beta E_\mathrm{prim})/\beta^2\simeq P/(2\beta^2)$, so
that $|\Delta\beta|/\beta$ is constant, i.e., the ladder is geometric. For frREPIMD in the
quantum regime ($x\gg1$), $\mathrm{Var}(E_\mathrm{cv})\simeq(x-3)/(2\beta^2)\simeq\hbar\omega/(2\beta)$,
so that $|\Delta\beta|\,\beta^{-1/2}$ is constant, i.e., the replicas are spaced uniformly in
$\beta^{1/2}\propto T^{-1/2}$. In the classical regime ($x\ll1$),
$\mathrm{Var}(E_\mathrm{cv})\simeq1/(2\beta^2)$, and the geometric ladder is recovered.

\section{Software Implementation Details}

\subsection{1D Code}
The scripts, available on GitHub \cite{mohr_1d_remd_2026}, implement parallel MPI-based REPIMD and frREPIMD with nearest-neighbor replica exchange. Each replica is assigned a temperature from the input file and distributed across MPI ranks. Each rank propagates its assigned replicas for a fixed number of MD steps given by the exchange stride.

After each propagation block, all ranks synchronize and gather the potential energies, bead coordinates, and momenta on the root rank. Exchanges between neighboring temperature slots are attempted using an even--odd scheme, in which the even and odd sets of neighboring pairs are alternated deterministically. For a configuration moved from $T_i$ to $T_j$, bead fluctuations around the centroid are rescaled by $\sqrt{T_i/T_j}$, while momenta are rescaled by $\sqrt{T_j/T_i}$. The kinetic and spring contributions therefore cancel from the acceptance ratio, leaving only the physical potential energies at the original and rescaled configurations.

The root MPI rank evaluates the potential energies and applies the Metropolis criterion. Accepted exchanges and updated replica indices are broadcast to all MPI ranks, which update their local simulation objects. The replica assignment history is recorded for subsequent analysis.

\subsection{i-PI}
In i-PI \cite{Litman2024}, conventional REMD and REPIMD are implemented in the \texttt{ReplicaExchange} class of the \texttt{smotion} module. An exchange between two systems is performed by swapping their ensembles rather than their configurations, and by rescaling the momenta accordingly. The acceptance criterion is not implemented as an explicit energy expression but is computed generically from the logarithmic ensemble weight of each system,
\begin{equation}
\ell^{[i]} \equiv \texttt{lpens}^{[i]} = -\beta_{m(i)}\left[ K_P^{[i]} + S^{[i]} + V_P^{[i]} \right],
\label{eq:lpens}
\end{equation}
which is returned by the method \texttt{get\_lpens} of each ensemble object and includes all contributions of the respective ensemble; for the NVT simulations considered here, these are the kinetic, spring, and potential terms. With $\ell^{[i]}, \ell^{[j]}$ evaluated before and $\ell^{[i]\prime}, \ell^{[j]\prime}$ after the proposed exchange, the logarithm of the acceptance ratio is
\begin{equation}
\ln \frac{w(\mathbf X \rightarrow \mathbf Y)}{w(\mathbf Y \rightarrow \mathbf X)}
= \left(\ell^{[i]\prime} + \ell^{[j]\prime}\right) - \left(\ell^{[i]} + \ell^{[j]}\right)\,.
\label{eq:lpens_criterion}
\end{equation}
Because the spring term enters $\ell$ automatically whenever a system has more than one bead, the same routine performs REMD or REPIMD without any explicit distinction, and \autoref{eq:lpens_criterion} reproduces the conventional REPIMD criterion of the main text [\autoref{eq:conventional}], because the spring term in $\ell^{[i]\prime}$ and $\ell^{[j]\prime}$ is re-evaluated with the ring-polymer frequency of the new temperature. Note that \texttt{ReplicaExchange} attempts exchanges between all pairs of systems, each with probability $1/n_\mathrm{stride}$ per MD step, where $n_\mathrm{stride}$ is the exchange stride.

\begin{figure}
    \centering
    \includegraphics[scale=0.7]{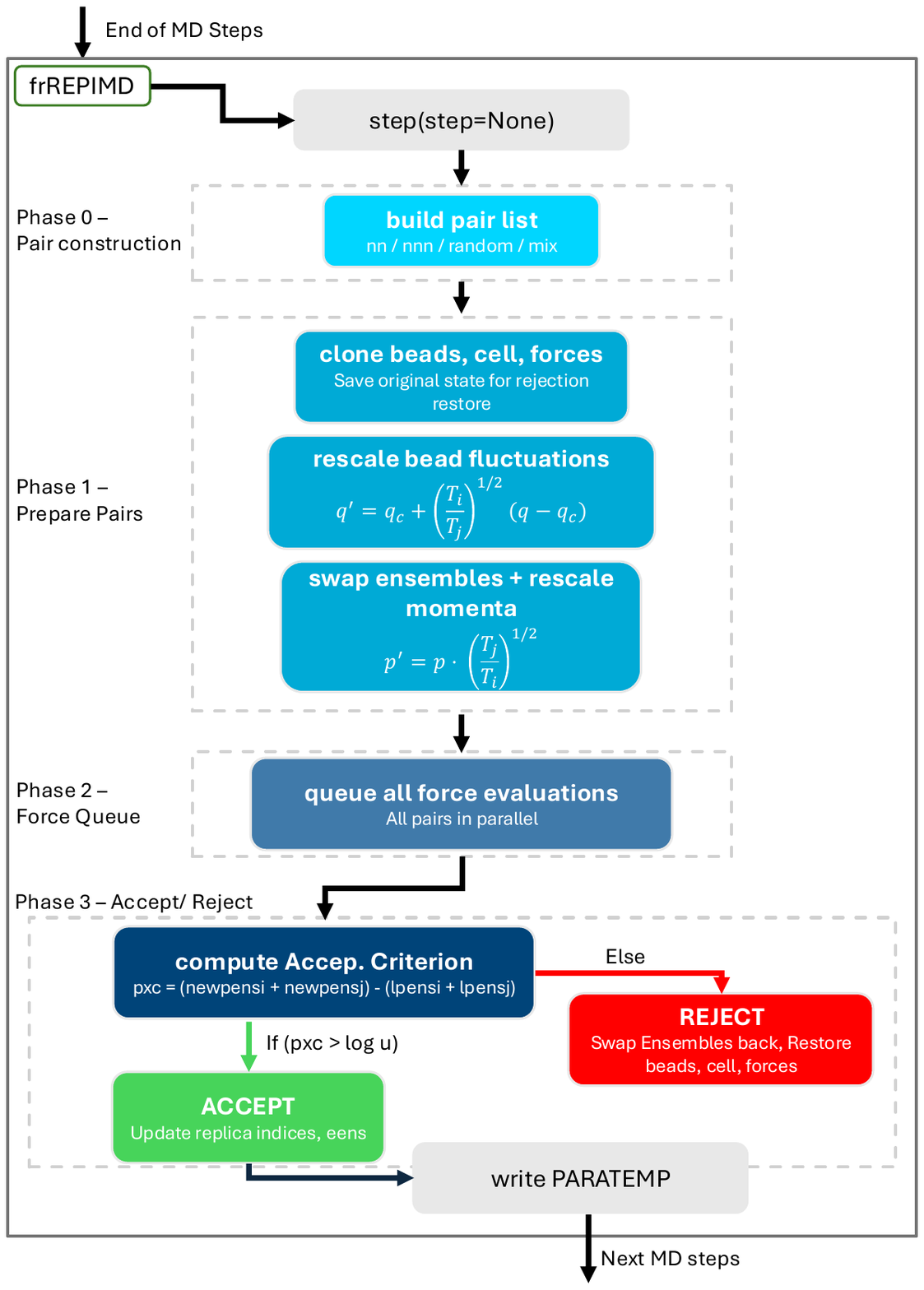}
    \caption{Flowchart of a single frREPIMD exchange step, illustrating pair construction, bead and momentum rescaling, parallel force evaluation, and the accept/reject decision as implemented in i-PI~\cite{mohr_frrepimd_2026}.}
    \label{fig:frREPIMD_iPI_Schematic}
\end{figure}

The frREPIMD algorithm is implemented in the \texttt{QReplicaExchange} class, which is based on \texttt{ReplicaExchange}; the modified code is available on GitHub \cite{mohr_frrepimd_2026}. Exchanges are attempted between successive blocks of MD steps, following the procedure illustrated in \autoref{fig:frREPIMD_iPI_Schematic}. First, a pair list is constructed using a nearest-neighbor (\texttt{nn}), next-nearest-neighbor (\texttt{nnn}), or mixed (\texttt{mix}) scheme, all of which generate disjoint pairs. In the mixed scheme, each exchange attempt uses random pairs with probability \texttt{rand\_mix}, next-nearest-neighbor pairs with probability \texttt{nnn\_mix}, and nearest-neighbor pairs otherwise. In the nearest-neighbor scheme, the even or the odd set of neighboring pairs is chosen at random with equal probability. For each proposed pair, the bead positions, cells, and forces are stored together with the current log-weights $\ell^{[i]}$ and $\ell^{[j]}$, so that the original state can be restored upon rejection. The bead fluctuations are then rescaled according to \autoref{eq:rescaling}, the ensembles are swapped, and the momenta are rescaled.

The acceptance test uses the same generic expression, \autoref{eq:lpens_criterion}, as the conventional implementation, now evaluated for the rescaled positions and momenta. Since the rescaling renders the kinetic and spring contributions invariant under the exchange, these terms cancel exactly in the difference of the log-weights  for the default choice of physical (RPMD) dynamical masses, and \autoref{eq:lpens_criterion} reduces to
\begin{equation}
\left(\ell^{[i]\prime} + \ell^{[j]\prime}\right) - \left(\ell^{[i]} + \ell^{[j]}\right) = -\Delta'\,,
\end{equation}
i.e., to the frREPIMD criterion of \autoref{frREPIMD}. The implementation therefore does not require a separate expression for the acceptance criterion; the cancellation follows directly from the invariance of the weights. In contrast to \texttt{ReplicaExchange}, where the exponentiated ratio is compared with a uniform random number $u \in [0,1)$, \texttt{QReplicaExchange} performs the test in logarithmic form, accepting the exchange if $\ln u$ is smaller than the log-weight difference.

Evaluating $\ell^{[i]\prime}$ and $\ell^{[j]\prime}$ requires the potential energy at the rescaled bead positions. In i-PI's dependency-tracking mechanism, rescaling the positions marks all force-dependent quantities as outdated, so that accessing the log-weights triggers a full force evaluation for every bead. Each proposed pair therefore requires $2P$ additional force evaluations, where $P$ is the number of beads. To reduce the waiting time, the required force evaluations for all proposed pairs are queued before any log-weight is accessed, so that they can be distributed among the available clients and performed in parallel. Accepted exchanges update the replica indices and the conserved-energy bookkeeping, whereas rejected exchanges restore the stored state. Replica assignments are recorded in the \texttt{PARATEMP} file. Restricting exchanges to neighboring replicas keeps the number of additional force evaluations linear in the number of replicas, whereas testing all pairs would lead to quadratic scaling. Timing benchmarks are reported in \autoref{tab:timing_reps} and \autoref{tab:timing_beads}.

\section{Benchmark of i-PI Implementation}

\subsection{Number of Replicas}

All benchmarks in Table~S1 were performed with a fixed number of $P=8$ beads and an exchange attempt after every MD step, i.e., $n_\mathrm{s}=1$. The double-well and \texttt{pswater} simulations were propagated for $n_\mathrm{MD}=500$ MD steps with time steps of $0.25\,\mathrm{fs}$ and $0.125\,\mathrm{fs}$, respectively, and the \texttt{elphmod} (downfolded minimal lattice model for TaS$_2$)\cite{schobert_2024_lattice_downfolding,schobert2023zenodo, berges2025} simulations for $n_\mathrm{MD}=12$ MD steps with a time step of $4.0\,\mathrm{fs}$. Consistent with Eqs.~(11) and (12) of the main text, the total number of force calls is
\begin{equation*}
    N_\mathrm{F} = N P\,(n_\mathrm{MD}+1) + 2P\,n_\mathrm{pairs}\,,
\end{equation*}
where the first term accounts for the dynamics including the initial evaluation, and the second term, present only for frREPIMD, accounts for the $2P$ additional potential-energy evaluations per proposed pair exchange, with $n_\mathrm{pairs}$ the total number of proposed pair exchanges. Since i-PI selects either the even or the odd set of neighboring pairs at random, there are on average $(N-1)/2$ pairs per exchange attempt. For the double well with $N=16$, for example, REPIMD requires $16\cdot8\cdot501 = 64\,128$ force calls. For frREPIMD, $n_\mathrm{pairs}=3\,753$ proposed pair exchanges, close to the expected $500\cdot7.5=3\,750$, add $2\cdot8\cdot3\,753 = 60\,048$ calls, giving a total of $124\,176$. For classical REMD, $P=1$ and the number of force calls reduces to $N\,(n_\mathrm{MD}+1)$.
The timings for the double-well and \texttt{pswater} potentials, whose force evaluations are inexpensive, are dominated by the overhead $t_\mathrm{O}$. For REMD and REPIMD, this overhead includes the exchange attempts between all $N(N-1)/2$ pairs in \texttt{ReplicaExchange} and therefore grows faster than linearly with $N$, so that frREPIMD can be faster than REPIMD for these potentials at large $N$ or small $P$ (Tables~S1 and S2). The numbers of force calls, and the timings for the force-dominated \texttt{elphmod} potential, show the expected factor of about two, e.g., $3\,088/1\,664\approx1.9$ force calls and $1229.5/685.4\approx1.8$ in time for $N=16$.

\begin{table}[H]
\centering

\resizebox{\textwidth}{!}{%
\begin{tabular}{l|cccccccc}
\toprule
\diagbox{Potential}{$N$} & 2 & 4 & 6 & 8 & 10 & 12 & 14 & 16 \\
\midrule
double-well, REMD & \makecell{$1.50 \pm 0.02$ \\ $1\,002$} & \makecell{$3.08 \pm 0.03$ \\ $2\,004$} & \makecell{$4.82 \pm 0.04$ \\ $3\,006$} & \makecell{$6.95 \pm 0.03$ \\ $4\,008$} & \makecell{$9.47 \pm 0.04$ \\ $5\,010$} & \makecell{$12.28 \pm 0.04$ \\ $6\,012$} & \makecell{$15.73 \pm 0.04$ \\ $7\,014$} & \makecell{$19.57 \pm 0.05$ \\ $8\,016$} \\
double-well, REPIMD & \makecell{$4.43 \pm 0.02$ \\ $8\,016$} & \makecell{$9.60 \pm 0.05$ \\ $16\,032$} & \makecell{$16.24 \pm 0.05$ \\ $24\,048$} & \makecell{$24.23 \pm 0.21$ \\ $32\,064$} & \makecell{$32.85 \pm 0.06$ \\ $40\,080$} & \makecell{$42.74 \pm 0.08$ \\ $48\,096$} & \makecell{$54.10 \pm 0.10$ \\ $56\,112$} & \makecell{$66.07 \pm 0.13$ \\ $64\,128$} \\
double-well, frREPIMD & \makecell{$5.72 \pm 0.08$ \\ $12\,176$} & \makecell{$13.69 \pm 0.23$ \\ $28\,096$} & \makecell{$20.55 \pm 0.09$ \\ $44\,064$} & \makecell{$27.89 \pm 0.10$ \\ $59\,904$} & \makecell{$35.44 \pm 0.13$ \\ $76\,048$} & \makecell{$43.26 \pm 0.14$ \\ $92\,288$} & \makecell{$50.90 \pm 0.17$ \\ $108\,176$} & \makecell{$58.86 \pm 0.22$ \\ $124\,176$} \\
\midrule
\texttt{\texttt{pswater}}, REMD & \makecell{$1.45 \pm 0.02$ \\ $1\,002$} & \makecell{$3.11 \pm 0.03$ \\ $2\,004$} & \makecell{$5.28 \pm 0.05$ \\ $3\,006$} & \makecell{$8.18 \pm 0.08$ \\ $4\,008$} & \makecell{$10.55 \pm 0.04$ \\ $5\,010$} & \makecell{$13.86 \pm 0.06$ \\ $6\,012$} & \makecell{$18.10 \pm 0.07$ \\ $7\,014$} & \makecell{$22.62 \pm 0.08$ \\ $8\,016$} \\
\texttt{\texttt{pswater}}, REPIMD & \makecell{$4.59 \pm 0.03$ \\ $8\,016$} & \makecell{$10.16 \pm 0.04$ \\ $16\,032$} & \makecell{$16.91 \pm 0.06$ \\ $24\,048$} & \makecell{$25.44 \pm 0.06$ \\ $32\,064$} & \makecell{$35.22 \pm 0.06$ \\ $40\,080$} & \makecell{$46.12 \pm 0.07$ \\ $48\,096$} & \makecell{$58.29 \pm 0.10$ \\ $56\,112$} & \makecell{$71.56 \pm 0.10$ \\ $64\,128$} \\
\texttt{\texttt{pswater}}, frREPIMD & \makecell{$6.06 \pm 0.09$ \\ $12\,224$} & \makecell{$13.66 \pm 0.10$ \\ $28\,128$} & \makecell{$21.86 \pm 0.13$ \\ $44\,336$} & \makecell{$31.34 \pm 0.21$ \\ $60\,144$} & \makecell{$37.23 \pm 0.15$ \\ $76\,032$} & \makecell{$45.10 \pm 0.18$ \\ $92\,048$} & \makecell{$53.54 \pm 0.22$ \\ $108\,368$} & \makecell{$61.53 \pm 0.25$ \\ $124\,080$} \\
\midrule
\texttt{elphmod}, REMD & \makecell{$11.90 \pm 0.64$ \\ $26$} & \makecell{$22.88 \pm 0.47$ \\ $52$} & \makecell{$34.12 \pm 0.21$ \\ $78$} & \makecell{$46.80 \pm 0.64$ \\ $104$} & \makecell{$58.96 \pm 0.36$ \\ $130$} & \makecell{$70.92 \pm 0.29$ \\ $156$} & \makecell{$84.02 \pm 0.35$ \\ $182$} & \makecell{$98.10 \pm 0.46$ \\ $208$} \\
\texttt{elphmod}, REPIMD & \makecell{$80.24 \pm 0.34$ \\ $208$} & \makecell{$161.03 \pm 0.51$ \\ $416$} & \makecell{$255.50 \pm 5.68$ \\ $624$} & \makecell{$329.18 \pm 0.78$ \\ $832$} & \makecell{$416.81 \pm 1.07$ \\ $1\,040$} & \makecell{$505.62 \pm 2.83$ \\ $1\,248$} & \makecell{$590.21 \pm 2.02$ \\ $1\,456$} & \makecell{$685.38 \pm 2.15$ \\ $1\,664$} \\
\texttt{elphmod}, frREPIMD & \makecell{$126.00 \pm 12.40$ \\ $304$} & \makecell{$305.97 \pm 12.85$ \\ $736$} & \makecell{$457.80 \pm 12.13$ \\ $1\,104$} & \makecell{$608.88 \pm 11.70$ \\ $1\,472$} & \makecell{$804.40 \pm 11.66$ \\ $1\,936$} & \makecell{$947.22 \pm 11.62$ \\ $2\,272$} & \makecell{$1074.90 \pm 12.96$ \\ $2\,688$} & \makecell{$1229.50 \pm 12.48$ \\ $3\,088$} \\
\midrule
\bottomrule
\end{tabular}%
}
\caption{Average time per simulation step in ms $\pm$ SEM (top) and total force calls (bottom) for different potentials and numbers of replicas $N$. All simulations were performed on an Apple M3 Pro processor with only one external client, i.e., a single core. \texttt{elphmod} denotes the downfolded model potential \cite{schobert_2024_lattice_downfolding, schobert2023zenodo, berges2025} that is used for TaS$_2$. Fixed number of beads ($P=8$), varying number of replicas.}
\label{tab:timing_reps}
\end{table}

\subsection{Number of Beads}
All benchmarks in Table~S2 were performed with a fixed number of $N=8$ temperature replicas and an exchange attempt after every MD step, i.e., $n_\mathrm{s}=1$. The replicas spanned $300$--$1000\,\mathrm{K}$ for the double well, $20$--$58.61\,\mathrm{K}$ for \texttt{pswater}, and $50$--$150\,\mathrm{K}$ for \texttt{elphmod}. The double-well and \texttt{pswater} simulations were propagated for $n_\mathrm{MD}=500$ MD steps with time steps of $0.25\,\mathrm{fs}$ and $0.125\,\mathrm{fs}$, respectively, and the \texttt{elphmod} (downfolded minimal lattice model for TaS$_2$)\cite{schobert_2024_lattice_downfolding,schobert2023zenodo, berges2025} simulations for $n_\mathrm{MD}=12$ MD steps with a time step of $4.0\,\mathrm{fs}$. The total number of force calls follows the same expression as in Table~S1,
\begin{equation*}
    N_\mathrm{F} = N P\,(n_\mathrm{MD}+1) + 2P\,n_\mathrm{pairs}\,,
\end{equation*}
with on average $(N-1)/2=3.5$ pairs per exchange attempt. For the double well with $P=128$, for example, REPIMD requires $8\cdot128\cdot501 = 513\,024$ force calls. For frREPIMD, $n_\mathrm{pairs}=1\,757$ proposed pair exchanges, close to the expected $500\cdot3.5=1\,750$, add $2\cdot128\cdot1\,757 = 449\,792$ calls, giving a total of $962\,816$. The standalone PIMD reference consists of a single replica, $N=1$, and therefore requires $P\,(n_\mathrm{MD}+1)$ force calls.

\begin{table}[H]
\centering

\resizebox{\textwidth}{!}{%
\begin{tabular}{l|ccccccc}
\toprule
\diagbox{Potential}{$P$} & 2 & 4 & 8 & 16 & 32 & 64 & 128 \\
\midrule
double-well, PIMD & \makecell{$0.99 \pm 0.02$ \\ $1\,002$} & \makecell{$1.37 \pm 0.02$ \\ $2\,004$} & \makecell{$1.99 \pm 0.02$ \\ $4\,008$} & \makecell{$3.34 \pm 0.02$ \\ $8\,016$} & \makecell{$5.96 \pm 0.02$ \\ $16\,032$} & \makecell{$11.44 \pm 0.02$ \\ $32\,064$} & \makecell{$23.11 \pm 0.04$ \\ $64\,128$} \\
double-well, REPIMD & \makecell{$11.97 \pm 0.04$ \\ $8\,016$} & \makecell{$16.52 \pm 0.08$ \\ $16\,032$} & \makecell{$24.52 \pm 0.12$ \\ $32\,064$} & \makecell{$36.91 \pm 0.03$ \\ $64\,128$} & \makecell{$64.11 \pm 0.08$ \\ $128\,256$} & \makecell{$122.58 \pm 0.16$ \\ $256\,512$} & \makecell{$249.46 \pm 0.39$ \\ $513\,024$} \\
double-well, frREPIMD & \makecell{$10.64 \pm 0.06$ \\ $14\,976$} & \makecell{$16.75 \pm 0.08$ \\ $29\,984$} & \makecell{$27.97 \pm 0.11$ \\ $59\,904$} & \makecell{$50.64 \pm 0.20$ \\ $120\,576$} & \makecell{$96.99 \pm 0.37$ \\ $239\,104$} & \makecell{$200.22 \pm 0.76$ \\ $480\,896$} & \makecell{$466.74 \pm 2.20$ \\ $962\,816$} \\
\midrule
\texttt{\texttt{pswater}}, PIMD & \makecell{$1.00 \pm 0.01$ \\ $1\,002$} & \makecell{$1.36 \pm 0.02$ \\ $2\,004$} & \makecell{$2.13 \pm 0.02$ \\ $4\,008$} & \makecell{$3.54 \pm 0.02$ \\ $8\,016$} & \makecell{$6.45 \pm 0.03$ \\ $16\,032$} & \makecell{$14.16 \pm 0.02$ \\ $32\,064$} & \makecell{$25.30 \pm 0.02$ \\ $64\,128$} \\
\texttt{\texttt{pswater}}, REPIMD & \makecell{$14.22 \pm 0.09$ \\ $8\,016$} & \makecell{$17.97 \pm 0.05$ \\ $16\,032$} & \makecell{$24.88 \pm 0.04$ \\ $32\,064$} & \makecell{$39.48 \pm 0.05$ \\ $64\,128$} & \makecell{$69.01 \pm 0.08$ \\ $128\,256$} & \makecell{$145.54 \pm 0.14$ \\ $256\,512$} & \makecell{$287.37 \pm 0.61$ \\ $513\,024$} \\
\texttt{\texttt{pswater}}, frREPIMD & \makecell{$10.79 \pm 0.07$ \\ $15\,028$} & \makecell{$17.34 \pm 0.10$ \\ $30\,080$} & \makecell{$29.70 \pm 0.14$ \\ $60\,144$} & \makecell{$54.73 \pm 0.24$ \\ $119\,840$} & \makecell{$107.01 \pm 0.42$ \\ $240\,448$} & \makecell{$222.16 \pm 0.87$ \\ $481\,024$} & \makecell{$485.01 \pm 2.05$ \\ $960\,512$} \\
\midrule
\texttt{elphmod}, PIMD & \makecell{$12.01 \pm 0.82$ \\ $26$} & \makecell{$20.94 \pm 0.49$ \\ $52$} & \makecell{$39.09 \pm 0.21$ \\ $104$} & \makecell{$79.26 \pm 0.15$ \\ $208$} & \makecell{$157.17 \pm 0.37$ \\ $416$} & \makecell{$310.86 \pm 0.49$ \\ $832$} & \makecell{$623.13 \pm 3.23$ \\ $1\,664$} \\
\texttt{elphmod}, REPIMD & \makecell{$91.11 \pm 0.50$ \\ $208$} & \makecell{$176.45 \pm 2.87$ \\ $416$} & \makecell{$320.00 \pm 0.80$ \\ $832$} & \makecell{$650.83 \pm 2.48$ \\ $1\,664$} & \makecell{$1277.30 \pm 4.43$ \\ $3\,328$} & \makecell{$2554.70 \pm 18.00$ \\ $6\,656$} & \makecell{$5068.50 \pm 11.53$ \\ $13\,312$} \\
\texttt{elphmod}, frREPIMD & \makecell{$150.70 \pm 3.50$ \\ $368$} & \makecell{$305.22 \pm 5.47$ \\ $752$} & \makecell{$566.84 \pm 12.43$ \\ $1\,472$} & \makecell{$1185.80 \pm 23.04$ \\ $3\,040$} & \makecell{$2310.90 \pm 44.72$ \\ $5\,952$} & \makecell{$4680.00 \pm 91.51$ \\ $11\,904$} & \makecell{$9173.50 \pm 165.68$ \\ $23\,296$} \\
\midrule
\bottomrule
\end{tabular}%
}
\caption{Average time per simulation step in ms $\pm$ SEM (top) and total force calls (bottom) for different potentials and numbers of beads $P$. All simulations were performed on an Apple M3 Pro processor with only one external client, i.e., a single core. \texttt{elphmod} denotes the downfolded model potential \cite{schobert_2024_lattice_downfolding, schobert2023zenodo, berges2025} that is used for TaS$_2$. Fixed number of replicas ($N=8$), varying number of beads. At $N=8$ and $P=8$, the REPIMD and frREPIMD timings in
\autoref{tab:timing_reps} and \autoref{tab:timing_beads} were measured in separate benchmark runs
with identical input settings.}
\label{tab:timing_beads}
\end{table}

\section{Additional Results}
\subsection{Wasserstein-1 Distance: 1D Potentials}
\begin{table}[H]
\centering
\small
\caption{Pairwise comparison of the distributions sampled at $T=300\,\mathrm{K}$ with REPIMD and frREPIMD using the one-dimensional (1D) reference implementation and i-PI. Off-diagonal entries give the normalized Wasserstein-1 distance $W_1^\ast = 100\,W_1/[(\sigma_1+\sigma_2)/2]$ in percent, where $\sigma_1$ and $\sigma_2$ are the standard deviations of the two distributions. Diagonal entries (in parentheses) give the finite-sampling reference $W_{1,\mathrm{half}}^\ast = 100\,W_1(X_{\mathrm{first}},X_{\mathrm{second}})/\sigma$ between the two consecutive halves of each trajectory; these characterize variations within a single finite trajectory and are not statistical uncertainties. Results are shown for the potential-energy and centroid-position distributions of the double-well (DW) and rugged multi-well (OSC) potentials.}
\label{tab:wasserstein_all_methods}
\vspace{0.7em}
\textbf{DW: Potential energy}
\vspace{0.2em}
\begin{tabular}{lcccc}
\hline
 & frREPIMD$_{\mathrm{1D}}$ & REPIMD$_{\mathrm{1D}}$ & frREPIMD$_{\mathrm{i\mbox{-}PI}}$ & REPIMD$_{\mathrm{i\mbox{-}PI}}$ \\
\hline
frREPIMD$_{\mathrm{1D}}$ & (0.09) & 0.35 & 0.49 & 0.24 \\
REPIMD$_{\mathrm{1D}}$ & 0.35 & (0.41) & 0.36 & 0.36 \\
frREPIMD$_{\mathrm{i\mbox{-}PI}}$ & 0.49 & 0.36 & (0.58) & 0.55 \\
REPIMD$_{\mathrm{i\mbox{-}PI}}$ & 0.24 & 0.36 & 0.55 & (0.76) \\
\hline
\end{tabular}

\vspace{0.7em}
\textbf{DW: Centroid position}
\vspace{0.2em}
\begin{tabular}{lcccc}
\hline
 & frREPIMD$_{\mathrm{1D}}$ & REPIMD$_{\mathrm{1D}}$ & frREPIMD$_{\mathrm{i\mbox{-}PI}}$ & REPIMD$_{\mathrm{i\mbox{-}PI}}$ \\
\hline
frREPIMD$_{\mathrm{1D}}$ & (0.20) & 0.86 & 2.06 & 1.32 \\
REPIMD$_{\mathrm{1D}}$ & 0.86 & (0.32) & 2.88 & 0.48 \\
frREPIMD$_{\mathrm{i\mbox{-}PI}}$ & 2.06 & 2.88 & (2.89) & 3.35 \\
REPIMD$_{\mathrm{i\mbox{-}PI}}$ & 1.32 & 0.48 & 3.35 & (2.86) \\
\hline
\end{tabular}

\vspace{0.7em}
\textbf{OSC: Potential energy}
\vspace{0.2em}
\begin{tabular}{lcccc}
\hline
 & frREPIMD$_{\mathrm{1D}}$ & REPIMD$_{\mathrm{1D}}$ & frREPIMD$_{\mathrm{i\mbox{-}PI}}$ & REPIMD$_{\mathrm{i\mbox{-}PI}}$ \\
\hline
frREPIMD$_{\mathrm{1D}}$ & (0.35) & 0.61 & 0.23 & 0.41 \\
REPIMD$_{\mathrm{1D}}$ & 0.61 & (1.39) & 0.60 & 0.51 \\
frREPIMD$_{\mathrm{i\mbox{-}PI}}$ & 0.23 & 0.60 & (0.97) & 0.56 \\
REPIMD$_{\mathrm{i\mbox{-}PI}}$ & 0.41 & 0.51 & 0.56 & (1.00) \\
\hline
\end{tabular}

\vspace{0.7em}
\textbf{OSC: Centroid position}
\vspace{0.2em}
\begin{tabular}{lcccc}
\hline
 & frREPIMD$_{\mathrm{1D}}$ & REPIMD$_{\mathrm{1D}}$ & frREPIMD$_{\mathrm{i\mbox{-}PI}}$ & REPIMD$_{\mathrm{i\mbox{-}PI}}$ \\
\hline
frREPIMD$_{\mathrm{1D}}$ & (4.37) & 1.27 & 5.94 & 4.15 \\
REPIMD$_{\mathrm{1D}}$ & 1.27 & (2.39) & 7.08 & 3.03 \\
frREPIMD$_{\mathrm{i\mbox{-}PI}}$ & 5.94 & 7.08 & (6.87) & 10.10 \\
REPIMD$_{\mathrm{i\mbox{-}PI}}$ & 4.15 & 3.03 & 10.10 & (15.03) \\
\hline
\end{tabular}

\end{table}

\subsection{Wasserstein-1 Distance: Single Water Molecule}

\begin{table}[H]
\centering
\small
\caption{Pairwise comparison of the distributions sampled for a single water molecule (\textsc{pswater} potential) at $T=20\,\mathrm{K}$ and $T=329\,\mathrm{K}$ with frREPIMD, REPIMD, and standalone PIMD in i-PI. Off-diagonal entries give the normalized Wasserstein-1 distance $W_1^\ast = 100\,W_1/[(\sigma_1+\sigma_2)/2]$ in percent, where $\sigma_1$ and $\sigma_2$ are the standard deviations of the two distributions. Diagonal entries (in parentheses) give the finite-sampling reference $W_{1,\mathrm{half}}^\ast = 100\,W_1(X_{\mathrm{first}},X_{\mathrm{second}})/\sigma$ between the two consecutive halves of each trajectory; these characterize variations within a single finite trajectory and are not statistical uncertainties. Results are shown for the potential energy, the centroid-virial kinetic energy, and the spring energy.}
\label{tab:wasserstein_h2o}
\vspace{0.7em}
\textbf{20\,K: Potential energy}\par
\vspace{0.2em}
\begin{tabular}{lccc}
\hline
 & frREPIMD & REPIMD & PIMD \\
\hline
frREPIMD & (4.87) & 2.31 & 1.21 \\
REPIMD   & 2.31 & (1.65) & 3.06 \\
PIMD     & 1.21 & 3.06 & (1.07) \\
\hline
\end{tabular}\par

\vspace{0.7em}
\textbf{20\,K: Kinetic energy (centroid virial)}\par
\vspace{0.2em}
\begin{tabular}{lccc}
\hline
 & frREPIMD & REPIMD & PIMD \\
\hline
frREPIMD & (1.70) & 1.68 & 2.35 \\
REPIMD   & 1.68 & (1.78) & 1.58 \\
PIMD     & 2.35 & 1.58 & (3.52) \\
\hline
\end{tabular}\par

\vspace{0.7em}
\textbf{20\,K: Spring energy}\par
\vspace{0.2em}
\begin{tabular}{lccc}
\hline
 & frREPIMD & REPIMD & PIMD \\
\hline
frREPIMD & (1.42) & 2.87 & 1.91 \\
REPIMD   & 2.87 & (1.37) & 1.50 \\
PIMD     & 1.91 & 1.50 & (0.74) \\
\hline
\end{tabular}\par

\vspace{0.7em}
\textbf{329\,K: Potential energy}\par
\vspace{0.2em}
\begin{tabular}{lccc}
\hline
 & frREPIMD & REPIMD & PIMD \\
\hline
frREPIMD & (1.53) & 0.90 & 0.93 \\
REPIMD   & 0.90 & (2.57) & 1.08 \\
PIMD     & 0.93 & 1.08 & (3.62) \\
\hline
\end{tabular}\par

\vspace{0.7em}
\textbf{329\,K: Kinetic energy (centroid virial)}\par
\vspace{0.2em}
\begin{tabular}{lccc}
\hline
 & frREPIMD & REPIMD & PIMD \\
\hline
frREPIMD & (1.25) & 1.39 & 1.97 \\
REPIMD   & 1.39 & (1.55) & 1.37 \\
PIMD     & 1.97 & 1.37 & (0.62) \\
\hline
\end{tabular}\par

\vspace{0.7em}
\textbf{329\,K: Spring energy}\par
\vspace{0.2em}
\begin{tabular}{lccc}
\hline
 & frREPIMD & REPIMD & PIMD \\
\hline
frREPIMD & (1.39) & 2.64 & 1.18 \\
REPIMD   & 2.64 & (2.94) & 2.83 \\
PIMD     & 1.18 & 2.83 & (3.19) \\
\hline
\end{tabular}
\end{table}

\subsection{Spring Energy of the Single Water Molecule at 400\,K}

\begin{figure}[htb]
    \centering
    \includegraphics[width=\textwidth]{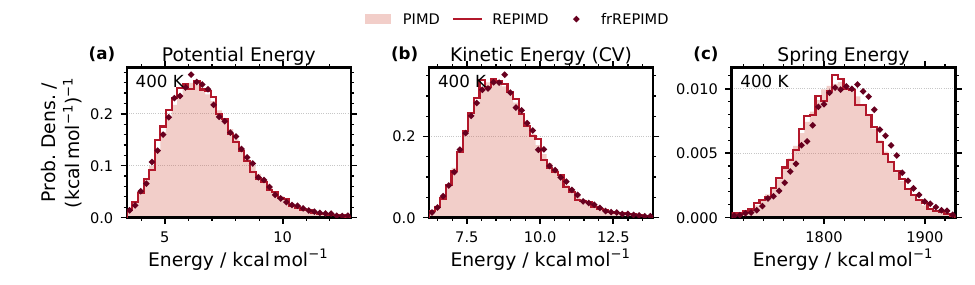}
    \caption{Probability density distributions of the potential energy (a), centroid-virial kinetic energy (b), and spring energy (c) of a single water molecule at $400\,\mathrm{K}$ from PIMD, REPIMD, and frREPIMD ($P=512$, $\Delta t = 0.125\,\mathrm{fs}$, $50\,\mathrm{ps}$).}
    \label{fig:Single_H2O_Energies_400K}
\end{figure}

At $400\,\mathrm{K}$, the potential and centroid-virial kinetic energy distributions of a single water molecule agree closely between PIMD, REPIMD, and frREPIMD (\autoref{fig:Single_H2O_Energies_400K}a,b), but the spring energy distributions do not (\autoref{fig:Single_H2O_Energies_400K}c). Over 5--50\,ps, the mean spring energy of REPIMD is $7.04\,\mathrm{kcal\,mol^{-1}}$ lower than that of frREPIMD, and PIMD is close to REPIMD. Although all three simulations use $\Delta t = 0.125\,\mathrm{fs}$, this offset is an integration artifact. One ring-polymer normal-mode pair is in resonance with the integrator and is not sampled by the dynamics, which frREPIMD compensates for through efficient replica exchange.

\begin{figure}[htb]
    \centering
    \includegraphics[width=0.85\linewidth]{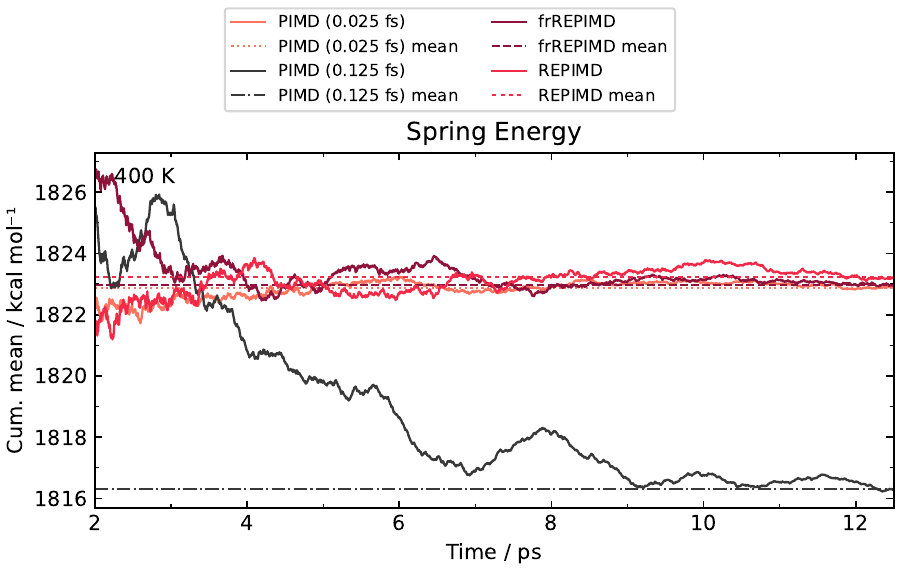}
    \caption{Cumulative mean spring energy of a single water molecule at $400\,\mathrm{K}$ for PIMD with time steps of $0.025$ and $0.125\,\mathrm{fs}$, frREPIMD, and REPIMD with three replicas at $395$, $400$, and $405\,\mathrm{K}$. Cumulative averages start at 1\,ps and are shown from 2 to 12.5\,ps. Horizontal lines indicate the means over 1--12.5\,ps.}
    \label{fig:Spring_Energy_CumMean_frREPIMD_vs_REPIMD}
\end{figure}

Two control simulations confirm that frREPIMD yields the correct value (\autoref{fig:Spring_Energy_CumMean_frREPIMD_vs_REPIMD}). Over 1--12.5\,ps, PIMD at $0.025\,\mathrm{fs}$, for which no resonance occurs, agrees with frREPIMD to within $0.079\,\mathrm{kcal\,mol^{-1}}$, and REPIMD at $0.125\,\mathrm{fs}$ with three closely spaced replicas at $395$, $400$, and $405\,\mathrm{K}$ agrees to within $0.27\,\mathrm{kcal\,mol^{-1}}$, whereas PIMD at $0.125\,\mathrm{fs}$ remains lower.

\begin{figure}[htb]
    \centering
    \includegraphics[width=\linewidth]{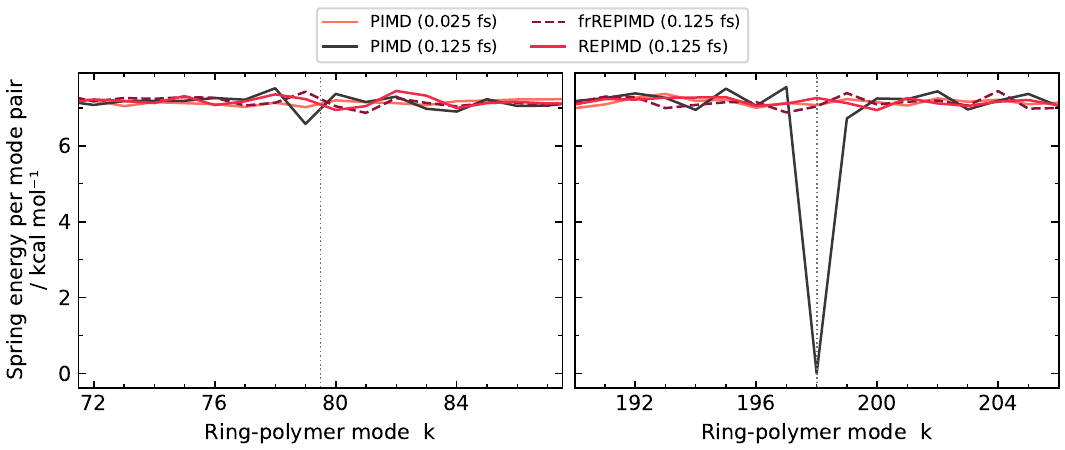}
    \caption{Mean spring energy per ring-polymer mode pair $(k,P-k)$ for a single water molecule at $400\,\mathrm{K}$ with $P=512$ beads, averaged over 1--10\,ps. Curves show PIMD at $0.025$ and $0.125\,\mathrm{fs}$, and frREPIMD and REPIMD with three replicas at $395$, $400$, and $405\,\mathrm{K}$, both at $0.125\,\mathrm{fs}$. Vertical dotted lines mark the predicted resonance positions at $k=79.498$ (left) and $k=198.006$ (right).}
    \label{fig:SpringResonance400K}
\end{figure}
To locate the missing contribution, we decompose the spring energy into its normal-mode contributions. Since the free ring polymer is propagated exactly over the full time step, this propagation becomes resonant when
\begin{equation}
    \omega_k \Delta t = n\pi, \qquad
    \omega_k = 2\,\omega_P \sin\!\left(\frac{\pi k}{P}\right),
    \qquad n=1,2,\ldots,
    \label{eq:resonance}
\end{equation}
with $\omega_P = P k_{\mathrm B}T/\hbar$ as in \autoref{eq:WPIREM}. At resonance, the free ring-polymer step maps $(\tilde{\mathbf q}_k,\tilde{\mathbf p}_k)$ onto $\pm(\tilde{\mathbf q}_k,\tilde{\mathbf p}_k)$, so that $\tilde{\mathbf q}_k$ is not advanced by its momentum. Because the thermostat acts only on the momenta, the mode retains its initial amplitude, a known loss of ergodicity of the exact free ring-polymer propagator~\cite{korol_cayley_2019}. For $P=512$, $T=400\,\mathrm{K}$, and $\Delta t=0.125\,\mathrm{fs}$, \autoref{eq:resonance} gives $k=79.498$ ($n=1$), halfway between two modes, which are therefore still sampled, and $k=198.006$ ($n=2$), which almost coincides with mode $k=198$. For $\Delta t=0.025\,\mathrm{fs}$, the largest $\omega_k\Delta t$ is $1.34<\pi$, so that no resonance occurs. At $20$ and $329\,\mathrm{K}$, it is $0.34$ and $5.51$, respectively. The resonance at $n=2$ is therefore not reached, and the $n=1$ resonance at $329\,\mathrm{K}$ ($k\approx98.75$) lies between two modes, consistent with the agreement of the spring energy distributions at this temperature (\autoref{tab:wasserstein_h2o}).

In PIMD at $0.125\,\mathrm{fs}$, only the mode pair $(198,314)$ deviates, whereas frREPIMD and three-replica REPIMD recover it (\autoref{fig:SpringResonance400K}). Over 1--10\,ps, this pair contributes $7.07\,\mathrm{kcal\,mol^{-1}}$ in PIMD at $0.025\,\mathrm{fs}$, close to the equipartition value $9\,k_{\mathrm B}T = 7.15\,\mathrm{kcal\,mol^{-1}}$ of a spring-dominated mode pair (two modes, three atoms, three Cartesian components), but less than $0.01\,\mathrm{kcal\,mol^{-1}}$ at $0.125\,\mathrm{fs}$, where it retains the vanishing amplitude of the initial configuration. This missing contribution matches the offset of $7.04\,\mathrm{kcal\,mol^{-1}}$ between REPIMD and frREPIMD. Because the spring energy of a spring-dominated mode scales as $\omega_k^2 \tilde{\mathbf q}_k^2$, it carries $k_{\mathrm B}T/2$ per degree of freedom irrespective of frequency, whereas the corresponding bead displacement scales as $\omega_k^{-1}$. For mode pair 198, this displacement is negligible compared with the overall quantum delocalization, so that its loss leaves the potential and centroid-virial kinetic energies unaffected.

Replica exchange explains why frREPIMD and three-replica REPIMD recover this contribution. Because $\omega_P$ depends on temperature, the resonance shifts to other modes at other temperatures, so that mode pair 198 is sampled normally in all other replicas and its frozen amplitude in the $400\,\mathrm{K}$ ensemble is refreshed whenever an exchange is accepted. Since the resonant step leaves the distribution of $\tilde{\mathbf q}_{198}$ invariant and both acceptance criteria satisfy detailed balance, these exchanges restore the correct distribution. The methods differ only in how often they occur. In conventional REPIMD with $P=512$, the spring term suppresses exchanges unless neighboring temperatures differ by less than about $2\,\%$ (\autoref{sec:si_spring}, $f=4599$). The original REPIMD simulation therefore exchanges rarely, and mode pair 198 retains its initial amplitude, as in PIMD at $0.125\,\mathrm{fs}$, whereas the three-replica setup satisfies this condition. frREPIMD removes the spring term from the acceptance criterion through the bead-fluctuation rescaling (\autoref{eq:rescaling}) and therefore exchanges efficiently even with widely spaced replicas. Because $\tilde{\mathbf q}_{198}$ is refreshed only at accepted exchanges, it is sampled less efficiently than the other modes, consistent with the remaining deviation of $0.27\,\mathrm{kcal\,mol^{-1}}$ for three-replica REPIMD within the short 1--12.5\,ps window.

However, this purely numerical artifact neither favors nor disfavors frREPIMD. Its better agreement arises only because frequent exchanges compensate for the frozen mode, and PIMD at a resonance-free time step yields the same spring energy. The artifact can be avoided by a sufficiently small time step or a strongly stable integrator such as the Cayley-modified propagator~\cite{korol_cayley_2019}.

\section{Bead Convergence}
\subsection{Asymmetric Double-Well}
\begin{figure}[H]
    \centering
    \includegraphics[width=0.8\linewidth]{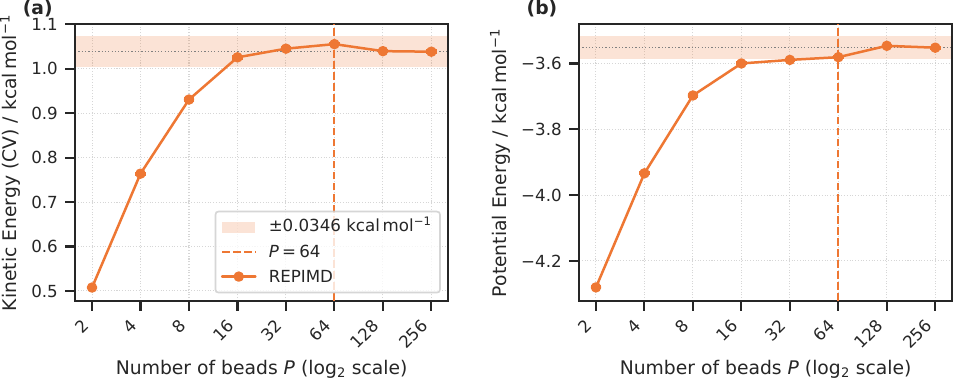}
    \caption{Convergence of (a) the centroid-virial kinetic energy and (b) the potential energy with the number of beads $P$ for the asymmetric double-well potential at $300\,\mathrm{K}$, obtained from REPIMD simulations. The dotted line marks the value obtained with the largest number of beads, and the shaded band indicates a deviation of $\pm0.035\,\mathrm{kcal\,mol^{-1}}$ ($\pm1.5\,\mathrm{meV}$) from it. The dashed line marks the $P = 64$ beads used in this work. }
    \label{fig:placeholder}
\end{figure}
\subsection{Rugged Multi-Well}
\begin{figure}[H]
    \centering
    \includegraphics[width=0.8\linewidth]{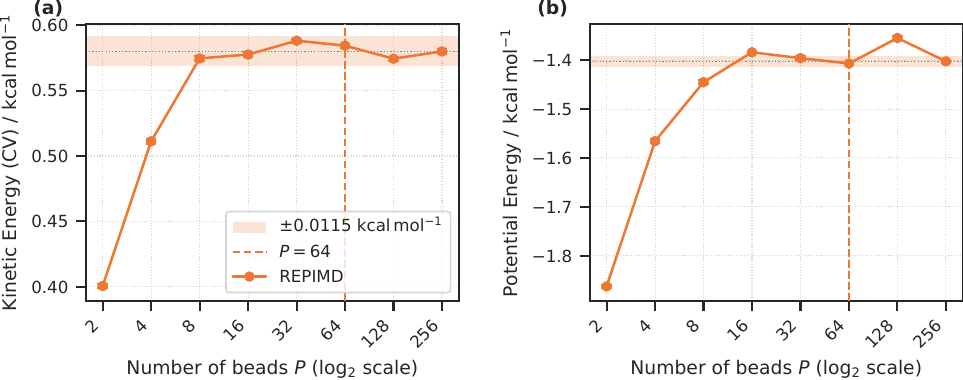}
    \caption{Convergence of (a) the centroid-virial kinetic energy and (b) the potential energy with the number of beads $P$ for the rugged multi-well potential at $300\,\mathrm{K}$, obtained from REPIMD simulations. The dotted line marks the value obtained with the largest number of beads, and the shaded band indicates a deviation of $\pm0.012\,\mathrm{kcal\,mol^{-1}}$ ($\pm0.5\,\mathrm{meV}$) from it. The dashed line marks the $P = 64$ beads used in this work.}
    \label{fig:placeholder}
\end{figure}
\subsection{Single Water Molecule}
\begin{figure}[H]
    \centering
    \includegraphics[width=0.8\linewidth]{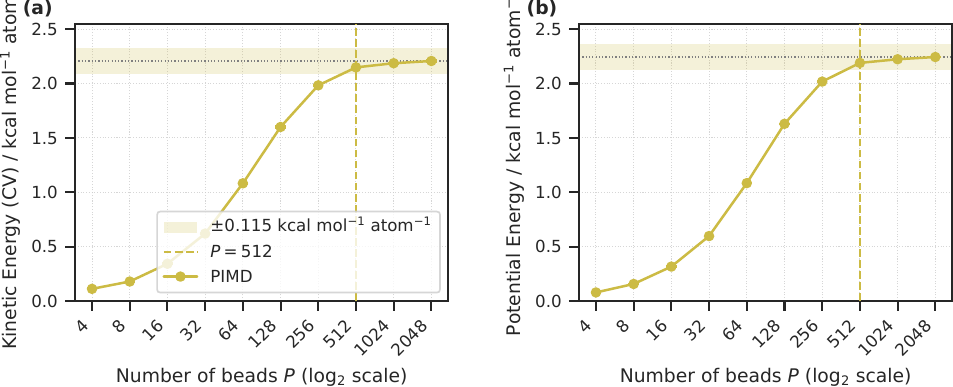}
    \caption{Convergence of (a) the centroid-virial kinetic energy and (b) the potential energy per atom with the number of beads $P$ for a single water molecule (\textsc{pswater} potential) at 20\,$\mathrm{K}$, obtained from PIMD simulations. The dotted line marks the value obtained with the largest number of beads, and the shaded band indicates a deviation of $\pm0.115\,\mathrm{kcal\,mol^{-1}\,atom^{-1}}$ ($\pm5\,\mathrm{meV\,atom^{-1}}$) from it. The dashed line marks the $P = 512$ beads used in this work.}
    \label{fig:placeholder}
\end{figure}

\section{Splined Rugged Multi-Well Potential}
\label{sec:si_osc_spline}
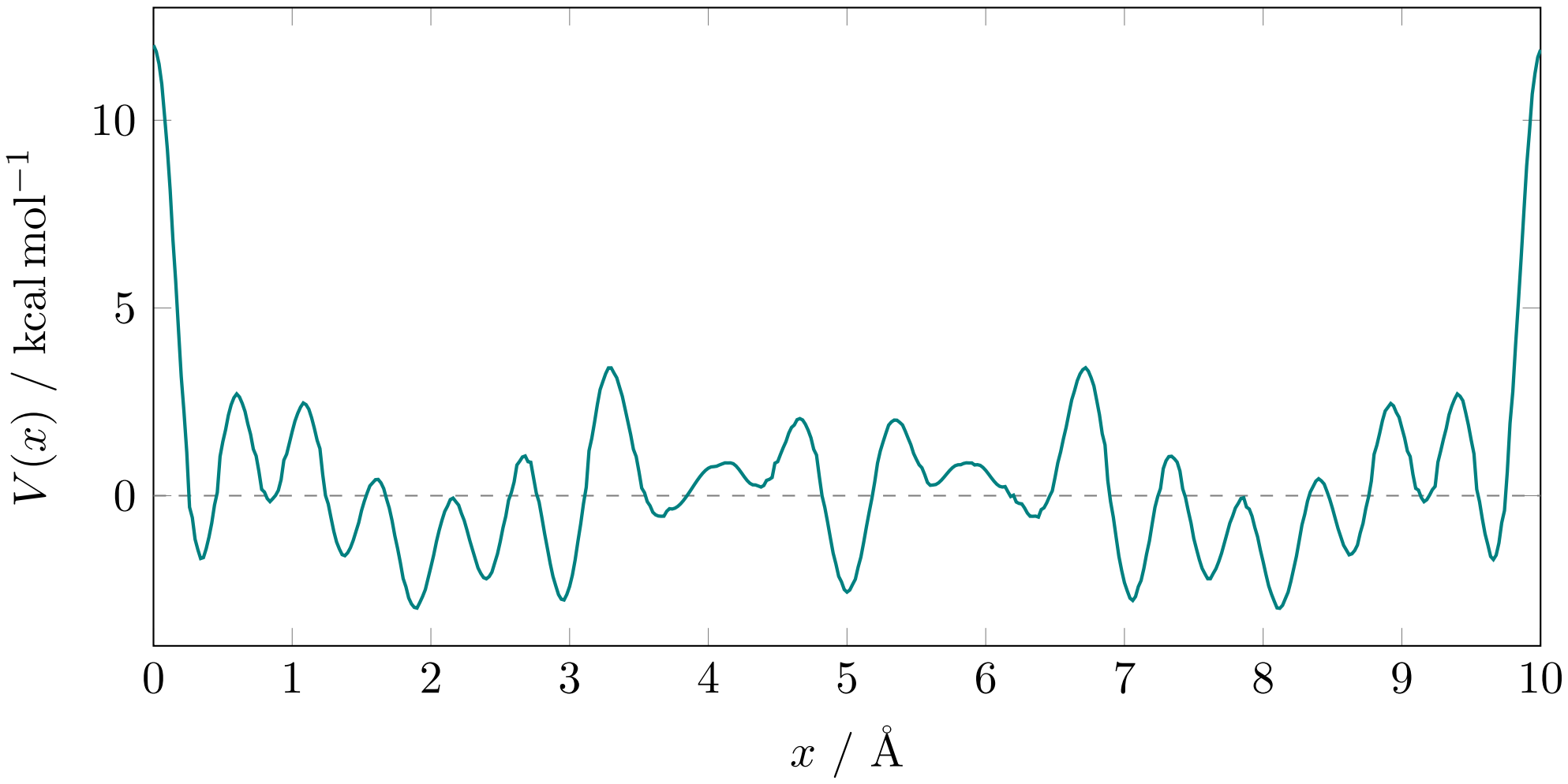
\begin{figure}[H]
    \centering
    \begin{tikzpicture}
    \begin{axis}[width=0.8\linewidth, height=0.42\linewidth,
        xmin=0, xmax=10, ymin=-4, ymax=13,
        xlabel={$x$ / \AA}, ylabel={$V(x)$ / $\mathrm{kcal\,mol^{-1}}$},
        tick label style={font=\small}, label style={font=\small}]
    \addplot[gray, dashed, thin, forget plot] coordinates {(0,0) (10,0)};
    \addplot[teal, thick] coordinates {(0,12.000) (0.02,11.830) (0.04,11.500) (0.06,10.960) (0.08,10.110) (0.1,9.233) (0.12,8.154) (0.14,6.826) (0.16,5.723) (0.18,4.437) (0.2,3.175) (0.22,2.227) (0.24,1.157) (0.26,-0.306) (0.28,-0.584) (0.3,-1.162) (0.32,-1.438) (0.34,-1.674) (0.36,-1.649) (0.38,-1.412) (0.4,-1.103) (0.42,-0.731) (0.44,-0.249) (0.46,0.086) (0.48,1.045) (0.5,1.440) (0.52,1.758) (0.54,2.144) (0.56,2.421) (0.58,2.609) (0.6,2.711) (0.62,2.628) (0.64,2.458) (0.66,2.243) (0.68,1.913) (0.7,1.634) (0.72,1.239) (0.74,1.060) (0.76,0.648) (0.78,0.166) (0.8,0.097) (0.82,-0.076) (0.84,-0.158) (0.86,-0.080) (0.88,0.007) (0.9,0.141) (0.92,0.425) (0.94,0.946) (0.96,1.106) (0.98,1.405) (1,1.707) (1.02,1.987) (1.04,2.193) (1.06,2.357) (1.08,2.470) (1.1,2.425) (1.12,2.304) (1.14,2.076) (1.16,1.791) (1.18,1.474) (1.2,1.253) (1.22,0.565) (1.24,0.007) (1.26,-0.221) (1.28,-0.591) (1.3,-0.948) (1.32,-1.233) (1.34,-1.418) (1.36,-1.570) (1.38,-1.599) (1.4,-1.521) (1.42,-1.385) (1.44,-1.191) (1.46,-0.952) (1.48,-0.715) (1.5,-0.396) (1.52,-0.148) (1.54,0.067) (1.56,0.261) (1.58,0.343) (1.6,0.426) (1.62,0.433) (1.64,0.343) (1.66,0.188) (1.68,-0.084) (1.7,-0.330) (1.72,-0.664) (1.74,-1.068) (1.76,-1.406) (1.78,-1.787) (1.8,-2.206) (1.82,-2.426) (1.84,-2.725) (1.86,-2.883) (1.88,-2.975) (1.9,-2.994) (1.92,-2.846) (1.94,-2.686) (1.96,-2.500) (1.98,-2.199) (2,-1.898) (2.02,-1.584) (2.04,-1.223) (2.06,-0.918) (2.08,-0.653) (2.1,-0.418) (2.12,-0.277) (2.14,-0.103) (2.16,-0.064) (2.18,-0.160) (2.2,-0.251) (2.22,-0.471) (2.24,-0.658) (2.26,-0.915) (2.28,-1.190) (2.3,-1.439) (2.32,-1.685) (2.34,-1.927) (2.36,-2.072) (2.38,-2.183) (2.4,-2.214) (2.42,-2.156) (2.44,-2.035) (2.46,-1.792) (2.48,-1.551) (2.5,-1.224) (2.52,-0.851) (2.54,-0.546) (2.56,-0.121) (2.58,0.081) (2.6,0.366) (2.62,0.816) (2.64,0.916) (2.66,1.031) (2.68,1.058) (2.7,0.906) (2.72,0.891) (2.74,0.479) (2.76,0.069) (2.78,-0.171) (2.8,-0.581) (2.82,-1.013) (2.84,-1.405) (2.86,-1.804) (2.88,-2.149) (2.9,-2.398) (2.92,-2.634) (2.94,-2.757) (2.96,-2.778) (2.98,-2.631) (3,-2.418) (3.02,-2.116) (3.04,-1.711) (3.06,-1.215) (3.08,-0.752) (3.1,-0.214) (3.12,0.224) (3.14,1.197) (3.16,1.529) (3.18,1.962) (3.2,2.425) (3.22,2.826) (3.24,3.041) (3.26,3.250) (3.28,3.403) (3.3,3.404) (3.32,3.267) (3.34,3.140) (3.36,2.892) (3.38,2.648) (3.4,2.311) (3.42,1.972) (3.44,1.631) (3.46,1.236) (3.48,1.042) (3.5,0.642) (3.52,0.202) (3.54,0.080) (3.56,-0.159) (3.58,-0.268) (3.6,-0.441) (3.62,-0.510) (3.64,-0.541) (3.66,-0.548) (3.68,-0.546) (3.7,-0.416) (3.72,-0.346) (3.74,-0.355) (3.76,-0.332) (3.78,-0.285) (3.8,-0.217) (3.82,-0.132) (3.84,-0.034) (3.86,0.073) (3.88,0.184) (3.9,0.297) (3.92,0.406) (3.94,0.508) (3.96,0.599) (3.98,0.675) (4,0.732) (4.02,0.766) (4.04,0.774) (4.06,0.785) (4.08,0.818) (4.1,0.847) (4.12,0.874) (4.14,0.872) (4.16,0.874) (4.18,0.852) (4.2,0.792) (4.22,0.705) (4.24,0.604) (4.26,0.499) (4.28,0.404) (4.3,0.330) (4.32,0.289) (4.34,0.286) (4.36,0.259) (4.38,0.230) (4.4,0.271) (4.42,0.408) (4.44,0.435) (4.46,0.484) (4.48,0.865) (4.5,0.905) (4.52,1.097) (4.54,1.279) (4.56,1.442) (4.58,1.665) (4.6,1.818) (4.62,1.883) (4.64,2.024) (4.66,2.054) (4.68,2.017) (4.7,1.903) (4.72,1.743) (4.74,1.541) (4.76,1.234) (4.78,1.084) (4.8,0.518) (4.82,-0.005) (4.84,-0.314) (4.86,-0.705) (4.88,-1.123) (4.9,-1.530) (4.92,-1.819) (4.94,-2.148) (4.96,-2.293) (4.98,-2.499) (5,-2.569) (5.02,-2.513) (5.04,-2.366) (5.06,-2.226) (5.08,-1.905) (5.1,-1.636) (5.12,-1.246) (5.14,-0.827) (5.16,-0.434) (5.18,-0.061) (5.2,0.371) (5.22,0.867) (5.24,1.191) (5.26,1.432) (5.28,1.661) (5.3,1.879) (5.32,1.964) (5.34,2.014) (5.36,2.010) (5.38,1.953) (5.4,1.885) (5.42,1.719) (5.44,1.535) (5.46,1.359) (5.48,1.125) (5.5,0.968) (5.52,0.822) (5.54,0.744) (5.56,0.562) (5.58,0.352) (5.6,0.277) (5.62,0.285) (5.64,0.297) (5.66,0.342) (5.68,0.411) (5.7,0.495) (5.72,0.584) (5.74,0.671) (5.76,0.745) (5.78,0.799) (5.8,0.823) (5.82,0.825) (5.84,0.858) (5.86,0.875) (5.88,0.871) (5.9,0.872) (5.92,0.818) (5.94,0.826) (5.96,0.808) (5.98,0.753) (6,0.674) (6.02,0.579) (6.04,0.479) (6.06,0.385) (6.08,0.305) (6.1,0.250) (6.12,0.231) (6.14,0.242) (6.16,0.105) (6.18,-0.023) (6.2,0.013) (6.22,-0.168) (6.24,-0.206) (6.26,-0.218) (6.28,-0.327) (6.3,-0.462) (6.32,-0.548) (6.34,-0.549) (6.36,-0.545) (6.38,-0.570) (6.4,-0.371) (6.42,-0.324) (6.44,-0.189) (6.46,-0.018) (6.48,0.128) (6.5,0.493) (6.52,0.880) (6.54,1.164) (6.56,1.513) (6.58,1.825) (6.6,2.195) (6.62,2.552) (6.64,2.793) (6.66,3.063) (6.68,3.243) (6.7,3.357) (6.72,3.408) (6.74,3.318) (6.76,3.140) (6.78,2.921) (6.8,2.544) (6.82,2.157) (6.84,1.650) (6.86,1.353) (6.88,0.403) (6.9,-0.156) (6.92,-0.574) (6.94,-1.102) (6.96,-1.614) (6.98,-1.991) (7,-2.315) (7.02,-2.532) (7.04,-2.729) (7.06,-2.792) (7.08,-2.688) (7.1,-2.425) (7.12,-2.261) (7.14,-1.941) (7.16,-1.548) (7.18,-1.209) (7.2,-0.752) (7.22,-0.311) (7.24,-0.024) (7.26,0.191) (7.28,0.720) (7.3,0.931) (7.32,1.041) (7.34,1.050) (7.36,0.984) (7.38,0.894) (7.4,0.658) (7.42,0.183) (7.44,-0.045) (7.46,-0.402) (7.48,-0.728) (7.5,-1.140) (7.52,-1.428) (7.54,-1.704) (7.56,-1.936) (7.58,-2.078) (7.6,-2.211) (7.62,-2.211) (7.64,-2.072) (7.66,-1.944) (7.68,-1.756) (7.7,-1.536) (7.72,-1.269) (7.74,-1.002) (7.76,-0.730) (7.78,-0.544) (7.8,-0.327) (7.82,-0.210) (7.84,-0.074) (7.86,-0.054) (7.88,-0.303) (7.9,-0.356) (7.92,-0.547) (7.94,-0.845) (7.96,-1.094) (7.98,-1.447) (8,-1.758) (8.02,-2.093) (8.04,-2.402) (8.06,-2.621) (8.08,-2.810) (8.1,-2.989) (8.12,-3.000) (8.14,-2.921) (8.16,-2.744) (8.18,-2.569) (8.2,-2.281) (8.22,-1.948) (8.24,-1.613) (8.26,-1.198) (8.28,-0.777) (8.3,-0.495) (8.32,-0.145) (8.34,0.098) (8.36,0.241) (8.38,0.387) (8.4,0.452) (8.42,0.395) (8.44,0.310) (8.46,0.116) (8.48,-0.092) (8.5,-0.339) (8.52,-0.610) (8.54,-0.876) (8.56,-1.098) (8.58,-1.321) (8.6,-1.446) (8.62,-1.575) (8.64,-1.548) (8.66,-1.461) (8.68,-1.315) (8.7,-0.993) (8.72,-0.740) (8.74,-0.344) (8.76,-0.032) (8.78,0.390) (8.8,1.103) (8.82,1.346) (8.84,1.660) (8.86,1.995) (8.88,2.256) (8.9,2.355) (8.92,2.456) (8.94,2.393) (8.96,2.217) (8.98,2.088) (9,1.808) (9.02,1.536) (9.04,1.188) (9.06,1.044) (9.08,0.566) (9.1,0.195) (9.12,0.148) (9.14,-0.049) (9.16,-0.160) (9.18,-0.107) (9.2,0.015) (9.22,0.159) (9.24,0.247) (9.26,0.892) (9.28,1.188) (9.3,1.504) (9.32,1.790) (9.34,2.154) (9.36,2.385) (9.38,2.569) (9.4,2.710) (9.42,2.648) (9.44,2.530) (9.46,2.216) (9.48,1.880) (9.5,1.481) (9.52,1.115) (9.54,0.169) (9.56,-0.158) (9.58,-0.612) (9.6,-1.018) (9.62,-1.306) (9.64,-1.618) (9.66,-1.701) (9.68,-1.584) (9.7,-1.260) (9.72,-0.722) (9.74,-0.396) (9.76,0.622) (9.78,1.931) (9.8,2.772) (9.82,4.012) (9.84,5.146) (9.86,6.325) (9.88,7.569) (9.9,8.788) (9.92,9.699) (9.94,10.695) (9.96,11.248) (9.98,11.677) (10,11.877)};
    \end{axis}
    \end{tikzpicture}
    \caption{Cubic-spline representation of the rugged multi-well potential used for the one-dimensional benchmarks (Sec.~III\,A\,2 of the main text), obtained from the digitized potential of Peng \textit{et al.}~\cite{voth2014}.}
    \label{fig:si_osc_spline}
\end{figure}

For the rugged multi-well potential (Sec.~III\,A\,2 of the main text), we did not evaluate the Fourier cosine series directly. Instead, we digitized the potential plotted by Peng \textit{et al.}~\cite{voth2014} and represented it by a cubic spline with 562 intervals on $0\le x\le10$\,\AA. The resulting potential is shown in \autoref{fig:si_osc_spline}. The spline coefficients are provided in the file \texttt{spline\_coeffs.dat}, which is identical in the one-dimensional code (\texttt{1D-Code/spline\_coeffs.dat})~\cite{mohr_1d_remd_2026} and in the i-PI implementation (\texttt{ipi/pes/spline\_coeffs.dat}, used by the \texttt{VOTH\_OSC} driver)~\cite{mohr_frrepimd_2026}.

\bibliography{bibliography}